\documentclass[%
 aip,
 amsmath,amssymb,
 reprint,
 floatfix,
 raggedbottom,
]{revtex4-1}

\usepackage{amsmath}
\usepackage{amssymb}
\usepackage{multirow}
\usepackage{xcolor}
\newif\ifshowfigureintro
\showfigureintrofalse
\definecolor{figureintrocolor}{RGB}{190,55,0}

\usepackage{graphicx}
\usepackage{dcolumn}
\usepackage{bm}
\usepackage{upgreek}
\usepackage{placeins}
\usepackage{needspace}
\usepackage{float}
\usepackage{flafter}
\usepackage{capt-of}
\usepackage[percent]{overpic}
\usepackage{etoolbox}
\usepackage{fontspec}

\newcommand{\singlefigwidth}{8.5cm}
\makeatletter
\long\def\@makecaption#1#2{%
  \vskip\abovecaptionskip
  \begingroup
  \normalsize
  \setlength{\parindent}{0pt}%
  \leftskip=0pt
  \rightskip=0pt
  \parfillskip=0pt plus 1fil
  #1. #2\par
  \endgroup
  \vskip\belowcaptionskip}
\makeatother
\makeatletter
\newenvironment{norulewidetext}{%
  \par\ignorespaces
  \onecolumngrid
  \vskip8\p@
  \prep@math@patch
}{%
  \par\vskip8\p@
  \twocolumngrid\global\@ignoretrue
  \@endpetrue
}
\makeatother

\AtBeginDocument{\apptocmd{\thebibliography}{\normalsize}{}{}}

\begin{document}
\title[Finite-extensibility effects in piezo-driven extensional rheometry]{Numerical investigation of concentration and finite-extensibility effects on filament thinning in piezo-driven extensional rheometry}

\author{Haruki Ishikawa}
\author{Masakazu Muto}
\author{Tomohiro Nimura}
\author{Shinji Tamano}
\email{tamano.shinji@nitech.ac.jp}
\affiliation{
Department of Mechanical Engineering, Nagoya Institute of Technology, Nagoya, Japan
}

\begin{abstract}
We numerically investigated the stretching, thinning, and breakup of filaments in very dilute aqueous
polyethylene oxide (PEO) solutions under conditions representative of ejection from a piezo-driven extensional
rheometer equipped with a drop-on-demand (DOD) head. The liquid--gas interface was captured using a
volume-of-fluid method. The viscoelastic response of the liquid phase was described using the
finitely extensible nonlinear elastic--Peterlin (FENE-P) model. For each of the seven polymer concentrations, the
model relaxation time was set to the extensional relaxation time obtained from the DOD measurements and was held constant,
whereas eight values of the finite extensibility parameter $L^2$ were compared. At the reference value $L^2=3720$, the simulations reproduced the experimentally observed transition from a nearly
concentration-independent extensional relaxation time at low concentrations to a power-law increase with
concentration. Regarding the finite extensibility effects, the extensional relaxation time extracted from the
simulated filament thinning and the time integral of the mean axial polymer stress up to nozzle pinch-off
varied nonmonotonically with $L^2$ at the representative high concentration. Furthermore, spatiotemporal distributions of the chain
stretch and polymer stress revealed that regions of high stretch and stress were localized under
the representative low-concentration condition, whereas they extended over a wide range and persisted for a long time
under the representative high-concentration condition.
\end{abstract}

\maketitle
\thispagestyle{article}

\section{Introduction}

Inkjet technology enables noncontact, on-demand ejection of minute liquid volumes for
high-spatial-resolution patterning, and is therefore used in applications such as printing and
functional-material patterning.\cite{derby2010inkjet,basaran2013nonstandard} In these applications, processing
accuracy and print quality depend on the volume, flight velocity, and landing position of the ejected
droplets, and the presence and number of satellite droplets (small secondary droplets behind the main
droplet). Stretching, thinning, and breakup of the liquid column ejected from the nozzle, hereafter
referred to as the filament, govern satellite droplet formation. Understanding and controlling filament
behavior is important.\cite{basaran2013nonstandard}

Inkjet droplet ejection and breakup have primarily been characterized for Newtonian fluids using dimensionless
groups, such as the Reynolds, Weber, and Ohnesorge numbers, which describe the relationships between inertial,
viscous, and surface-tension
forces.\cite{derby2010inkjet,basaran2013nonstandard,nallan2014systematic,liu2019experimental} However, practical inks contain additives, such as polymers, surfactants, and fine particles, which affect droplet deformation
and breakup.\cite{basaran2013nonstandard,lohse2022} For polymer solutions, these dimensionless groups alone
cannot describe the elastic contribution associated with polymer-chain
deformation.\cite{basaran2013nonstandard,hoath2012jetting,mcilroy2013modelling} In particular, low-viscosity
polymer solutions can exhibit shear-rate-independent viscosity while showing viscoelastic effects arising
from polymer-chain stretching in an extensional flow, with the molecular weight and concentration affecting the droplet
formation and breakup.\cite{rehage1991viscoelastic,tirtaatmadja2006drop,hoath2012jetting,mcilroy2013modelling}
Understanding the ejection and breakup of low-viscosity polymer solutions requires considering
polymer elasticity and characterizing rheological properties in extensional
flow.\cite{mckinley2005visco,McKinley2002}

Many extensional rheometry techniques evaluate the extensional properties of fluids based on the temporal evolution of
the filament diameter.\cite{Anna2001,McKinley2002,mckinley2005visco} Representative techniques include
capillary breakup extensional rheometry (CaBER),\cite{Anna2001,McKinley2002,mckinley2000extract} slow
retraction method (SRM),\cite{campodeano2010srm} liquid dripping
(LD),\cite{amarouchene2001inhibition,tamano2017dynamics,muto2023rheological} dripping-onto-substrate (DoS)
rheometry,\cite{dinic2015extensional,dinic2017pinch} and Rayleigh--Ohnesorge jetting extensional rheometry
(ROJER).\cite{mathues2018caber}

\Needspace{3\baselineskip}
Recently, our research group developed a piezo-driven extensional rheometer equipped with a drop-on-demand
(DOD) head. It was used to evaluate the extensional properties at the time and length scales relevant to practical
inkjet ejection.\cite{matsuda2024development,matsuda2025extensional,matsuda2026solvent} This technique is
hereafter referred to as the DOD method.

Experiments using the DOD method have examined the effects of various factors, including the polymer concentration, molecular weight,
solvent viscosity, and nozzle diameter, on extensional properties of dilute polymer
solutions.\cite{matsuda2024development,matsuda2025extensional,matsuda2026solvent} The aqueous polyethylene
oxide (PEO) solutions used in these experiments were extremely dilute, with concentrations far below the
polymer-coil overlap concentration. These solutions had shear viscosities comparable to that of water and
exhibited a shear-rate-independent viscosity over the range
examined.\cite{matsuda2024development,matsuda2025extensional} Nevertheless, an exponential decrease in
filament diameter, reflecting the polymer elasticity, was observed in the extensional flow, demonstrating that
extensional properties can be evaluated from this diameter
decay.\cite{matsuda2024development,matsuda2025extensional}

Extensional rheometry reveals the external filament shape, whereas a direct evaluation of the
internal polymer chain stretching and polymer stress distribution remains difficult. Flow birefringence measurements
offer a promising means of evaluating internal stress fields during extensional flow; studies have related
stress to birefringence in uniaxial extensional flows of polymer solutions and wormlike micellar
solutions.\cite{rothstein2002comparison,rothstein2003transient,muto2025rheooptical} However, quantifying
stress from birefringence requires verifying the stress-optical rule and stress-optical coefficient
for the fluid and flow conditions of interest.\cite{muto2025rheooptical} Numerical simulations can provide
model-based estimates of the chain stretch and polymer stress that can be related to changes in the filament shape.
Therefore, they are useful for examining the effect of the internal polymer response on thinning and breakup.

In numerical simulations of the viscoelastic response of polymer solutions, the polymer stress associated with
chain deformation is described by a constitutive equation. One such model, the finitely extensible nonlinear
elastic--Peterlin (FENE-P) model, accounts for the finite extensibility of polymer chains and is widely used
to simulate filament deformation and breakup involving free
interfaces.\cite{bousfield1986nonlinear,clasen2006beads,ardekani2010dynamics,dinic2019macromolecular,zinelis2024fluid}
The finite extensibility parameter $L^2$ in this model sets the upper limit on the chain stretch and affects
the simulated filament thinning and breakup. Although $L^2$ depends on polymer type and molecular weight,
different estimates have been reported, even for PEO with the same molecular weight (discussed further in
Sec.~\ref{sec:solution_parameters}).\cite{campodeano2010srm,dinic2020flexibility,calabrese2024stretch}
Reproducing filament thinning and breakup in actual polymer solutions requires understanding how the
choice of $L^2$ affects numerical results.

Previous numerical studies on techniques such as LD, DoS rheometry, and ROJER examined the effects of the
finite extensibility parameter $L^2$ on filament thinning and
breakup.\cite{yamamoto2024,zinelis2024fluid,zinelis2024transition} However, few studies have systematically
examined the relationship between the choice of $L^2$ and the extensional relaxation time evaluated from
filament diameter decay under conditions corresponding to experiments. In particular, in a piezo-driven DOD
head, after ejection, the liquid near the nozzle flows back into it; the filament stretches
and thins in a flow field that varies in space and
time.\cite{matsuda2024development,matsuda2025extensional} Under these complex driving conditions,
polymer chain stretching and relaxation compete, making it necessary to consider the effects of $L^2$ together
with the flow history. Numerical studies on DOD ejection have also reported that the elastic contribution
associated with chain stretching governs the ejection behavior.\cite{mcilroy2013modelling}

In this study, we numerically investigated filament stretching, thinning, and breakup in very dilute aqueous
PEO solutions under ejection conditions corresponding to the DOD measurements.\cite{matsuda2025extensional} For
each concentration, the experimental extensional relaxation time $\lambda_{\mathrm{E}}^{\mathrm{Exp}}$ was
assigned to the FENE-P model relaxation time $\lambda$, and the extensional relaxation time
$\lambda_{\mathrm{E}}^{\mathrm{Sim}}$ was obtained from the simulated filament diameter decay. Seven
polymer concentrations $c$ and eight values of the finite extensibility parameter $L^2$ were considered. For
each of the three representative concentrations $c$, we first compared the filament shapes at three values of $L^2$
(1450, 3720, and 13700). Subsequently, we compared the diameter evolution and concentration dependence of the
extensional relaxation times at a reference value $L^2=3720$ with the experimental results. Finally, we varied
$L^2$ at each concentration to evaluate its effect on the extensional relaxation time, nozzle pinch-off time,
and droplet count, and examined the spatial and temporal evolution of the polymer-chain stretch and polymer stress
in relation to the filament thinning.

\section{Numerical Method}

We performed two-dimensional axisymmetric simulations of two-phase liquid--gas flows using
rheoInterFoam implemented in RheoTool in OpenFOAM v9. RheoTool is a framework for viscoelastic flow
simulations based on OpenFOAM\textsuperscript{\textregistered}, and rheoInterFoam is a solver for two-phase
flow with free interfaces.\cite{pimenta2017stabilization,habla2011openfoam} The liquid--gas interface was
captured using the volume-of-fluid (VOF) method. The gas-phase stress was described by the Newtonian
constitutive law, and the viscoelastic response of the liquid phase was described using the FENE-P model.

\subsection{Governing equations and constitutive model}

Both phases were assumed to be incompressible. In the VOF method, the liquid--gas interface
was tracked by solving an advection equation for the dimensionless liquid volume fraction $\alpha$, which
represents the fraction of a computational cell occupied by the liquid phase.\cite{hirt1981volume} Here,
$\alpha=1$ corresponds to the liquid phase, $\alpha=0$ corresponds to the gas phase, and $0<\alpha<1$ corresponds to the cells containing
the interface. The subscripts $\mathrm{l}$ and $\mathrm{g}$ denote the liquid and gas
phases, respectively; $\mathrm{s}$ and $\mathrm{p}$ denote the solvent and polymer components,
respectively. The solvent viscosity in the liquid phase, $\eta_{\mathrm{l,s}}$, was included in the mixture
viscosity, whereas the contribution of polymer chain deformation to the continuum stress was treated separately
as the polymer stress $\bm{\tau}_{\mathrm{p}}$. The mixture density $\rho_{\mathrm{m}}~[\mathrm{kg/m^3}]$ and
viscosity $\eta_{\mathrm{m}}~[\mathrm{Pa{\cdot}s}]$ are given by the following equations,
respectively.
\begin{align}
\rho_{\mathrm{m}}&=\alpha\rho_{\mathrm{l}}+(1-\alpha)\rho_{\mathrm{g}}, \\
\eta_{\mathrm{m}}&=\alpha\eta_{\mathrm{l,s}}+(1-\alpha)\eta_{\mathrm{g}}.
\end{align}
Here, $\rho_{\mathrm{l}}$ and $\rho_{\mathrm{g}}$ are the densities of the aqueous polymer solution and
the gas phase, respectively, in $[\mathrm{kg/m^3}]$, and $\eta_{\mathrm{l,s}}$ and $\eta_{\mathrm{g}}$ are the
solvent viscosity in the liquid phase and the gas-phase viscosity, respectively, in $[\mathrm{Pa{\cdot}s}]$.

The two-phase liquid–gas flow is governed by the following continuity and momentum
equations.\cite{habla2011openfoam}
\begin{align}
\nabla \cdot \bm{u} &= 0, \\
\rho_{\mathrm{m}}\left(\frac{\partial \bm{u}}{\partial t}+\bm{u}\cdot\nabla\bm{u}\right)
&= -\nabla p + \nabla\cdot\left(2\eta_{\mathrm{m}}\bm{D}+\bm{\tau}_{\mathrm{p}}\right)
\notag\\
&\quad + \rho_{\mathrm{m}}\bm{g} + \bm{f}_\sigma.
\end{align}
Here, $\bm{u}~[\mathrm{m/s}]$ is the velocity vector, $t~[\mathrm{s}]$ is the time, $p~[\mathrm{Pa}]$ is the pressure,
$\bm{g}~[\mathrm{m/s^2}]$ is the gravitational acceleration vector, and $\bm{f}_{\sigma}~[\mathrm{N/m^3}]$ is
the volumetric force due to surface tension. The rate of deformation tensor $\bm{D}~[\mathrm{s^{-1}}]$ is
defined as the symmetric part of the velocity gradient, as follows:
\begin{equation}
\bm{D}=\frac{\nabla\bm{u}+(\nabla\bm{u})^{\mathsf{T}}}{2}.
\end{equation}
Here, $\nabla$ is the spatial differential operator, and the superscript $\mathsf{T}$ denotes transposition.
The volumetric force owing to surface tension, $\bm{f}_{\sigma}$, is expressed using the continuum surface force
(CSF) model, as follows: \cite{brackbill1992continuum}
\begin{equation}
\bm{f}_{\sigma}=\Gamma\kappa\nabla\alpha,
\qquad
\kappa=-\nabla\cdot\left(\frac{\nabla\alpha}{\left|\nabla\alpha\right|}\right).
\label{eq:csf}
\end{equation}
Here, the subscript $\sigma$ in $\bm{f}_{\sigma}$ denotes the force owing to surface tension.
$\Gamma~[\mathrm{N/m}]$ is the surface tension and $\kappa~[\mathrm{m^{-1}}]$ is the interface curvature. The
liquid volume fraction gradient $\nabla\alpha~[\mathrm{m^{-1}}]$ is distributed near the liquid--gas
interface, and the CSF model represents the surface tension as a volumetric force acting near the interface. The
time evolution of the liquid volume fraction $\alpha$ is described by the following VOF
equation.\cite{habla2011openfoam}
\begin{equation}
\frac{\partial \alpha}{\partial t}
+\nabla\cdot(\alpha\bm{u})
+\nabla\cdot\left[\alpha(1-\alpha)\bm{u}_{c}\right]
=0.
\end{equation}
Here, $\bm{u}_{c}~[\mathrm{m/s}]$ is the interface compression velocity vector, and the third term on the
left-hand side is a compression term that suppresses numerical diffusion near the interface.

The polymer stress $\bm{\tau}_{\mathrm{p}}~[\mathrm{Pa}]$ in the momentum equation represents the contribution
of polymer-chain stretching and orientation to continuum stress rather than the force acting on
the individual polymer chains. In this study, $\bm{\tau}_{\mathrm{p}}$ was evaluated using the FENE-P
model,\cite{bird1980polymer,bird1987dynamics} which accounts for the finite extensibility of polymer chains.
In this model, the polymer chain is represented as a dumbbell consisting of two beads connected by a finitely
extensible nonlinear spring, and its orientation and stretch are described by a dimensionless conformation
tensor $\bm{A}$. The time evolution of $\bm{A}$ is governed by the equation:
\begin{equation}
\frac{\partial \bm{A}}{\partial t}
+\bm{u}\cdot\nabla\bm{A}
-(\nabla\bm{u})\bm{A}
-\bm{A}(\nabla\bm{u})^{\mathsf{T}}
=
-\frac{1}{\lambda}
\left[
f(\operatorname{tr}(\bm{A}))\bm{A}
-\bm{I}
\right].
\label{eq:fene_p_conformation}
\end{equation}
Here, $\lambda~[\mathrm{s}]$ is the relaxation time of the FENE-P model, $\bm{I}$ is the dimensionless
identity tensor, and $\operatorname{tr}(\bm{A})$ is the trace of $\bm{A}$. The dimensionless Peterlin function
$f$ in this equation is given by \cite{bird1987dynamics}
\begin{equation}
f\left(\operatorname{tr}(\bm{A})\right)
=
\frac{L^2}{L^2-\operatorname{tr}(\bm{A})}.
\end{equation}
The dimensionless finite extensibility parameter $L^2$ is defined as the squared ratio of the maximum
end-to-end distance of the polymer chain $R_{\mathrm{max}}~[\mathrm{m}]$ to the equilibrium root-mean-square
end-to-end distance $R_{\mathrm{us}}~[\mathrm{m}]$.\cite{DoiEdwards1986,Larson1999}
\begin{equation}
L^2
=
\left(
\frac{R_{\mathrm{max}}}{R_{\mathrm{us}}}
\right)^2.
\label{eq:fene_p_l2}
\end{equation}
A larger $L^2$ value allows the polymer chains to stretch further relative to their equilibrium coil dimensions. As
polymer chains stretch, $\operatorname{tr}(\bm{A})$ approaches the upper limit $L^2$, causing $f$ to increase.
Thus, the FENE-P model suppresses the unbounded chain stretching observed in the Oldroyd-B model and represents
the increase in the polymer stress associated with finite extensibility.\cite{bird1987dynamics} The polymer stress
$\bm{\tau}_{\mathrm{p}}$ is given by \cite{bird1987dynamics}
\begin{equation}
\bm{\tau}_{\mathrm{p}}
=
\frac{\eta_{\mathrm{l,p}}}{\lambda}
\left[
f\left(\operatorname{tr}(\bm{A})\right)\bm{A}
-\bm{I}
\right].
\label{eq:polymer_stress}
\end{equation}
Here, $\eta_{\mathrm{l,p}}~[\mathrm{Pa{\cdot}s}]$ represents the polymer contribution to the
viscosity of the liquid phase, and the zero-shear viscosity of the liquid phase,
$\eta_0~[\mathrm{Pa{\cdot}s}]$, is given as $\eta_0=\eta_{\mathrm{l,s}}+\eta_{\mathrm{l,p}}$.

We set the FENE-P model relaxation time $\lambda$ to
the extensional relaxation time $\lambda_{\mathrm{E}}^{\mathrm{Exp}}~[\mathrm{s}]$ to reproduce filament stretching and thinning. This experimental value was obtained from the temporal
decay in the filament diameter in the corresponding experiments.\cite{matsuda2025extensional} Here, $\lambda$
is an input parameter of the constitutive equation and is distinguished from the extensional relaxation time
$\lambda_{\mathrm{E}}^{\mathrm{Sim}}~[\mathrm{s}]$ evaluated from the time evolution of the simulated filament
diameter. The evaluation procedure is described in
Sec.~\ref{sec:analysis_metrics}.

An axisymmetric coordinate system is used. The nozzle exit is located at $z=0$. The axial
coordinate $z~[\mathrm{m}]$ is positive downward along the nozzle centerline, and the radial coordinate
$x~[\mathrm{m}]$ is positive outward from the centerline. The diagonal components $\tau_{\mathrm{p},zz}$ and
$\tau_{\mathrm{p},xx}$ of $\bm{\tau}_{\mathrm{p}}$ represent the axial and radial polymer stresses,
$~[\mathrm{Pa}]$, respectively. Input values for each concentration and other computational conditions
are given in Sec.~\ref{sec:solution_parameters}.

\Needspace{5\baselineskip}
\subsection{Computational setup and ejection waveform}
\label{sec:computational_setup}

\begin{figure}[!tbp]
\centering
\includegraphics[width=\singlefigwidth]{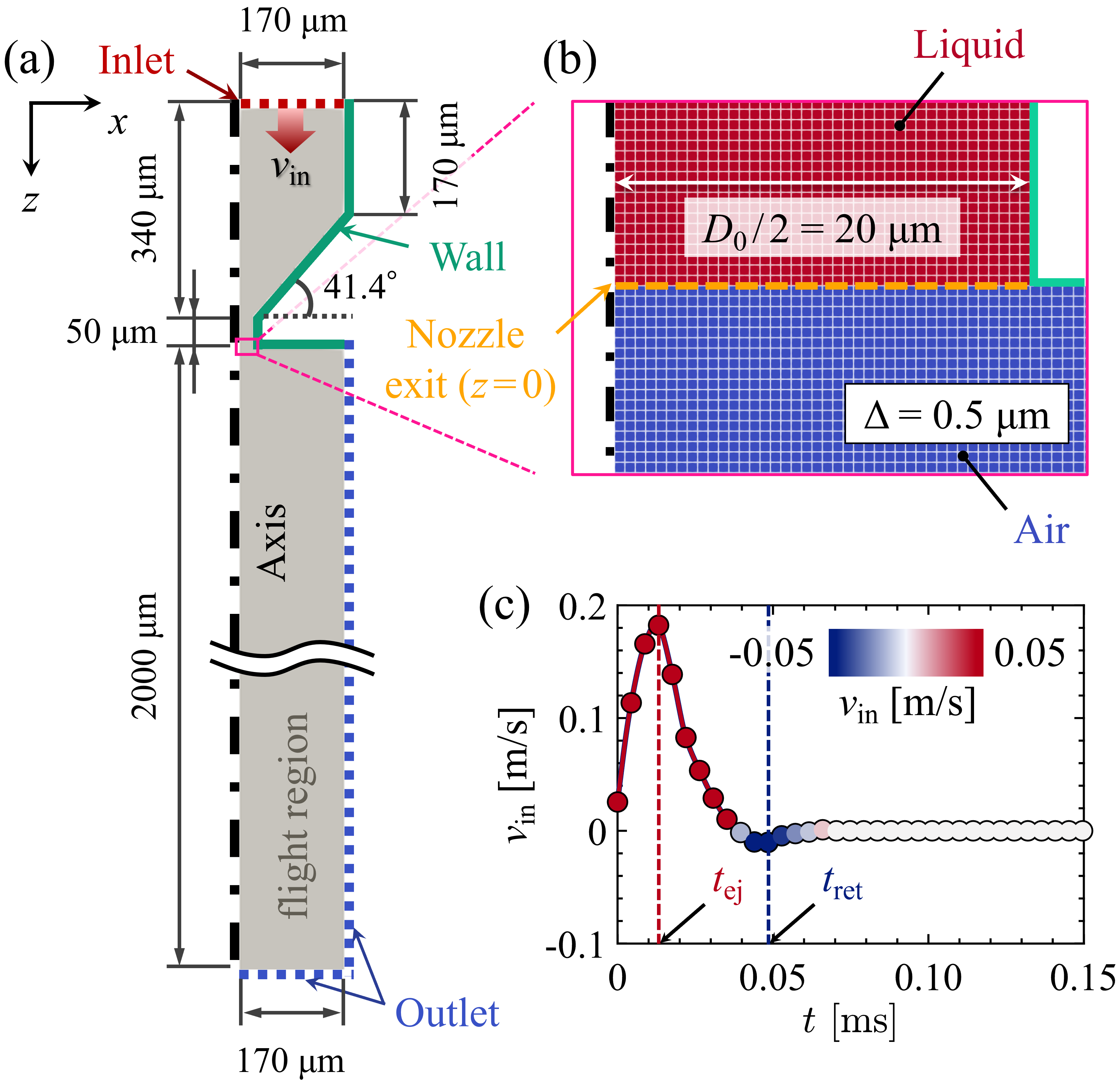}
\caption{Computational setup and prescribed inlet-velocity waveform. (a) Axisymmetric nozzle geometry, computational domain, and boundary conditions; dimensions are indicated in the panel. (b) Enlarged view of the mesh ($\Delta=0.5~\upmu\mathrm{m}$) and initial liquid--gas distribution near the nozzle exit, where $z=0$ is marked in orange. (c) Inlet velocity $v_{\mathrm{in}}(t)$ versus time $t$. Red, dark-blue, and white symbols denote outward flow ($v_{\mathrm{in}}>0$), reverse flow ($v_{\mathrm{in}}<0$), and zero inlet velocity, respectively. The red and blue dashed lines mark $t_{\mathrm{ej}}$ and $t_{\mathrm{ret}}$, at which the inlet velocity reaches a local maximum during ejection and a local minimum during reverse flow, respectively. Positive $z$ points downward, in the ejection direction.}
\label{fig:method}
\end{figure}

Figure~\ref{fig:method} shows (a) the computational domain and boundary conditions used to simulate the
ejection conditions of DOD rheometry; (b) the computational mesh and initial liquid distribution near the
nozzle exit; and (c) the velocity waveform prescribed at the inlet boundary.
The geometry of the computational domain was based on previous numerical studies on the DOD inkjet
heads.\cite{tofan2021numerical,tofan2022modeling} The geometric ratios of those studies were retained, and the
dimensions were scaled to the inner diameter of the nozzle, $D_0=40~\upmu\mathrm{m}$, used in the corresponding
experiments.\cite{matsuda2025extensional} An axisymmetric wedge model consisting of a sector-shaped domain was
adopted for the computational domain containing the circular nozzle. The circumferential opening angle (wedge
angle) was set to $\theta=1^{\circ}$ with one cell in the circumferential direction. This angle is the
out-of-plane opening angle relative to the cross-sectional view, as shown in Fig.~\ref{fig:method}(a) and not
the inclination angle of the nozzle wall. Because the wedge angle is sufficiently small, the effect of the
circumferential thickness of the domain on the computed axisymmetric flow field is assumed to be
negligible.\cite{greenshields2026wedge} Downstream of the nozzle exit, the computational domain extended
$2000~\upmu\mathrm{m}$ in the axial direction and $170~\upmu\mathrm{m}$ in the radial direction.

An axisymmetric boundary condition was imposed at the centerline, and a no-slip condition was imposed at the
nozzle wall. Open-pressure boundary conditions with a reference total pressure of zero were imposed at the
downstream and radially outer boundaries of the flight region, allowing for both inflow and outflow. Fixed contact
angles of $10^\circ$ and $90^\circ$ were prescribed at the inner nozzle wall and the wall surrounding the
nozzle exit, respectively. A systematic evaluation of the contact angle dependence is beyond the scope of this
study. Initially, the nozzle interior above the exit plane ($z=0$) was filled with the liquid, and both phases
were at rest. At $t=0$, the polymer stress was set to zero throughout the liquid phase, and a fixed zero polymer stress was prescribed at the inlet. In these experiments, the liquid was ejected by applying a voltage to a piezoelectric
actuator.\cite{matsuda2024development,matsuda2025extensional} A coupled simulation of actuator deformation and
flow inside the nozzle is computationally demanding and requires detailed information on the
internal geometry of the head, material properties, and driving conditions of the actuator. Therefore,
following the previous numerical studies on DOD inkjet heads\cite{tofan2021numerical,tofan2022modeling}, we
simulated the ejection by prescribing the time-dependent velocity $v_{\mathrm{in}}(t)~[\mathrm{m/s}]$ at the
upstream inlet boundary of the nozzle (labeled as the Inlet in Fig.~\ref{fig:method}(a)).
The prescribed inlet velocity waveform $v_{\mathrm{in}}(t)$ shown in Fig.~\ref{fig:method}(c) was determined
from the high-speed images acquired in the corresponding experiments.\cite{matsuda2025extensional} Specifically,
the total liquid volume outside the nozzle was obtained from the image at each time point, and the volume change
between successive images was divided by the time interval to calculate the volumetric flow rate. This flow
rate was then divided by the inlet cross-sectional area to obtain the time-dependent inlet velocity.
Let $V_i$ and $V_{i+1}~[\mathrm{m^3}]$ denote the total liquid volumes outside the nozzle at successive
imaging times $t_i$ and $t_{i+1}~[\mathrm{s}]$, respectively. Let $A_{\mathrm{in}}~[\mathrm{m^2}]$ denote
the inlet cross-sectional area. The mean inlet velocity $v_{\mathrm{in},i}~[\mathrm{m/s}]$ over this time
interval is expressed as follows:
\[
v_{\mathrm{in},i}=\frac{V_{i+1}-V_i}{A_{\mathrm{in}}(t_{i+1}-t_i)}.
\]
Time $t=0$ is defined as the start of the ejection (start of the simulation). With the positive $z$
direction pointing downward, $v_{\mathrm{in}}>0$ corresponds to ejection and $v_{\mathrm{in}}<0$ corresponds
to reverse flow at the inlet after ejection. The inlet velocity $v_{\mathrm{in}}(t)$ reached a local maximum
at $t_{\mathrm{ej}}~[\mathrm{s}]$ during ejection and a local minimum at $t_{\mathrm{ret}}~[\mathrm{s}]$
during reverse flow. The same inlet velocity waveform was prescribed for all 56 simulated conditions.

Pressure--velocity coupling was handled using the PIMPLE algorithm, which combines the pressure-implicit with splitting of operators (PISO) method and the semi-implicit method for pressure-linked equations
(SIMPLE).\cite{openfoam2022pimple,issa1986solution,patankar1980numerical} A first-order Euler scheme was used
for time integration. Both the flow and interface Courant numbers were limited to $0.1$ and
the time step was adjusted automatically. The multidimensional universal limiter for explicit solution
(MULES), which maintains the boundedness of the volume fraction, was applied to the interface
transport.\cite{deshpande2012interfoam} The convergent and universally bounded interpolation scheme for the
treatment of advection (CUBISTA) was used for the convective terms of the velocity and conformation tensor,
whereas the van Leer scheme was used for the convective term of the volume
fraction.\cite{alves2003cubista,vanleer1974ultimate}

The base grid spacing in the computational domain downstream from the nozzle exit was $0.5~\upmu\mathrm{m}$. With
an inner diameter of the nozzle, $D_0=40~\upmu\mathrm{m}$, this spacing corresponds to 80 cells across the diameter.
In the elastocapillary (EC) intervals used to evaluate the extensional relaxation time, as described in
Sec.~\ref{sec:concentration_dependence}, the ratio of the filament diameter to the inner diameter of the nozzle was
approximately $0.2$--$0.4$. The corresponding diameters of $8$--$16~\upmu\mathrm{m}$ were resolved with 16--32
cells across their diameters.

The effect of grid resolution was examined at the highest concentration, $c=5.0\times10^{-3}~\mathrm{wt.\%}$,
with $L^2=3720$ by varying the grid spacing $\Delta$ over the range $0.25$--$2.0~\upmu\mathrm{m}$. The
quantities evaluated were the time at which the filament detached from the liquid inside the nozzle (hereafter
referred to as the nozzle pinch-off time $t_{\mathrm{np}}$) and the extensional relaxation time
$\lambda_{\mathrm{E}}^{\mathrm{Sim}}$. Refining the grid from $\Delta=0.5~\upmu\mathrm{m}$ to
$0.25~\upmu\mathrm{m}$ increased $t_{\mathrm{np}}$ from $0.0792$ to $0.0836~\mathrm{ms}$. The extensional
relaxation time increased from approximately $0.127$ to $0.135~\mathrm{ms}$, approaching the experimental
value of $0.199~\mathrm{ms}$. Taking the results for the finest grid, $\Delta=0.25~\upmu\mathrm{m}$, as the
reference, the relative differences between the results on the two grids were approximately $5\,\%$ for the nozzle pinch-off time and
approximately $6\,\%$ for the extensional relaxation time. Because further refinement produced relatively
small changes in both quantities, we adopted $\Delta=0.5~\upmu\mathrm{m}$ to limit computational
cost.

\Needspace{5\baselineskip}
\subsection{Filament analysis and extensional-flow quantities}
\label{sec:analysis_metrics}

In extensional rheometry methods such as CaBER and LD, a cylindrical filament with a relatively
uniform diameter along the extension direction was formed, and its extensional properties were evaluated using
the time evolution of the minimum diameter $D_{\min}(t)~[\mathrm{m}]$ at a local
neck.\cite{Anna2001,McKinley2002,mckinley2005visco,kolte1999capillary} In contrast, the filament shape after
ejection in DOD rheometry is complex, and local thinning and breakup occur at multiple
locations.\cite{matsuda2024development,matsuda2025extensional,matsuda2026solvent} Thus, the minimum diameter
$D_{\min}(t)$ does not necessarily represent the thinning behavior of the cylindrical filament portion, and
the main filament portion may remain even after the local neck breaks.

Therefore, as in experiments using the DOD method\cite{matsuda2024development,matsuda2025extensional,matsuda2026solvent}, we
evaluated the extensional properties based on the time evolution of the mean diameter of a cylindrical filament
portion. Figure~\ref{fig:averaging_method} shows the analysis regions and the averaging procedures used to
evaluate the axially averaged filament diameter $D(t)$, normalized polymer chain stretch
$\operatorname{tr}(\bm{A})/L^2$, and axial polymer stress $\tau_{\mathrm{p},zz}$. First, a region
excluding the leading droplet and the trailing droplet near the nozzle was selected visually, as indicated by
the cyan outlines in panel (a). This region is referred to as the filament analysis region. The local diameter
$D(z_i,t)$ was determined at each axial position $z_i$ within this region and averaged in the axial direction
to obtain the mean filament diameter, $D(t)$. This procedure evaluated the thinning behavior of the filament
portion, with reduced sensitivity to the local neck and end shapes.

Next, we define the evaluation region for $\operatorname{tr}(\bm{A})/L^2$, which represents
polymer chain stretch relative to its upper limit (hereafter referred to as the normalized chain stretch), and the
axial polymer stress $\tau_{\mathrm{p},zz}$. The filament analysis region may retain thick, droplet-like
portions, where the normalized chain stretch and polymer stress were lower than those in the thinner portions.
Therefore, the time evolution of stretch and stress was evaluated at positions where the local diameter was no
more than 1.4 times the mean diameter; that is, where $D(z,t)\leq1.4D(t)$. These portions are referred to as the
thin-filament region. In panel (b), the thin-filament region is shown in blue, and the excluded thick portions
are shown in gray. At the three representative concentrations
($c=1.0\times10^{-4}$, $1.0\times10^{-3}$, and $5.0\times10^{-3}~\mathrm{wt.\%}$),
we tested multipliers of 1.0, 1.2, 1.4, 1.6, 1.8, and 2.0. The qualitative trends among conditions in the
evolution of stretch and stress were preserved over this range. A multiplier of
1.4 was then adopted because it excluded the thick portions while retaining the thin filament
region. This selection criterion was applied to evaluate the time evolution of stretch and stress,
whereas the mean diameter $D(t)$ was calculated over the entire filament analysis region.

\begin{norulewidetext}
\vspace*{\fill}
\noindent\begin{minipage}{\textwidth}
\centering
\includegraphics[width=0.8\textwidth]{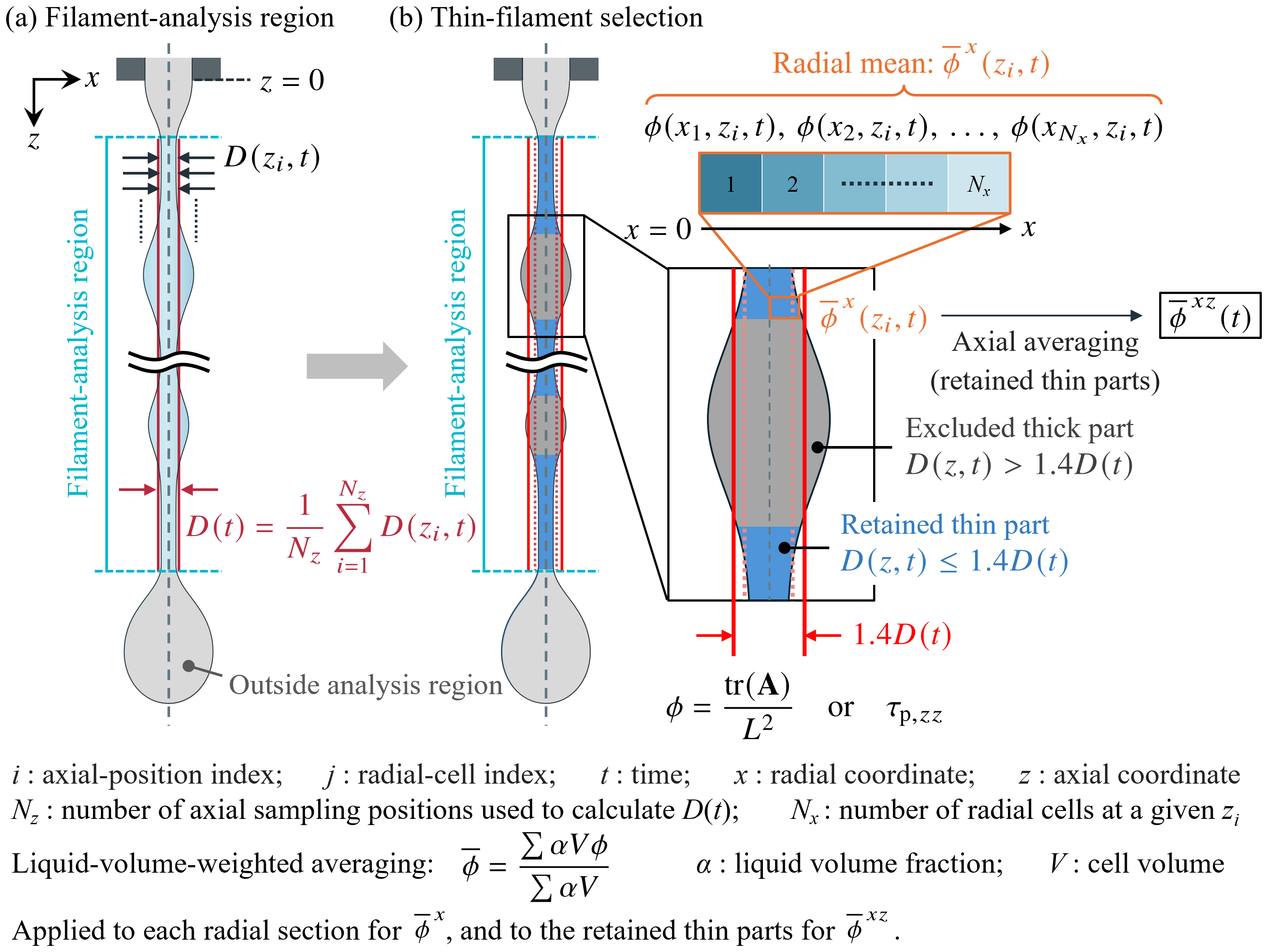}
\captionof{figure}{Filament-analysis region and spatial averaging procedure. (a) Local diameters $D(z_i,t)$ are averaged axially within the cyan-bounded analysis region to obtain $D(t)$. (b) Blue regions satisfy $D(z,t)\leq1.4D(t)$; thick gray regions are excluded from the thin-filament averages. The enlarged view illustrates radial averaging of $\phi=\operatorname{tr}(\bm{A})/L^2$ or $\tau_{\mathrm{p},zz}$. Superscripts $x$ and $xz$ denote radial averaging and subsequent axial averaging over the selected thin regions. Spatiotemporal maps show radial means over the entire flight region; time-series plots show the thin-region averages.}
\label{fig:averaging_method}
\end{minipage}
\newpage
\end{norulewidetext}

Let $\phi$ denote either the normalized chain stretch or axial polymer stress. The radial mean at each
time $t$ and the axial position $z_i$ is expressed as $\overline{\phi}^{\,x}(z_i,t)$. Stress and normalized chain
stretch are averaged over the liquid phase, with each cell weighted by its liquid volume, $\alpha V$,
where $V$ is the axisymmetric cell volume and incorporates the radial-coordinate weighting.
Thus, the average is $\sum \alpha V\phi/\sum \alpha V$, with both sums
taken over the relevant region. This weighting accounts for cell volume and the liquid fraction in
cells containing a liquid--gas interface. The spatiotemporal maps show these
radial means over the entire flight range. By contrast, time-series plots use
$\overline{\phi}^{\,xz}(t)$, which is further averaged in the axial direction over the thin-filament region,
to represent the state at each time point using a single value. The superscript $x$ denotes radial averaging and $xz$
denotes the average in both radial and axial directions. Hereafter,
$\overline{\operatorname{tr}(\bm{A})}^{\,xz}(t)/L^2$ and $\overline{\tau_{\mathrm{p},zz}}^{\,xz}(t)$ in the
thin-filament region are referred to as the mean normalized chain stretch and mean stress, respectively.

Using the mean filament diameter $D(t)~[\mathrm{m}]$, the dimensionless Hencky strain $\varepsilon$ and
the extensional strain rate $\dot{\varepsilon}~[\mathrm{s^{-1}}]$ for uniaxial extension are expressed as
follows.\cite{matsuda2024development,matsuda2025extensional,muto2023rheological}
\begin{align}
\varepsilon(t)
&=
2\ln\left(\frac{D_0}{D(t)}\right),
\label{eq:hencky_strain} \\
\dot{\varepsilon}(t)
&=
\frac{\mathrm{d}\varepsilon}{\mathrm{d}t}
=
-\frac{2}{D(t)}
\frac{\mathrm{d}D(t)}{\mathrm{d}t}.
\label{eq:extension_rate}
\end{align}
Here, $D_0~[\mathrm{m}]$ denotes the inner diameter of the nozzle.

During uniaxial extension of a polymer solution, an EC regime emerges in which the elastic stress arising from
polymer chains balances the capillary pressure, and the filament diameter decays exponentially. Theory shows
that the extensional strain rate defined in Eq. (\ref{eq:extension_rate}) is constant in this
regime.\cite{entov1997effect,McKinley2002,Anna2001,muto2023rheological} In DOD rheometry, intervals in which
the filament diameter decayed exponentially and the extensional strain rate was approximately constant have also
been observed experimentally; the extensional properties were evaluated by identifying these intervals as
the EC regime.\cite{matsuda2024development,matsuda2025extensional} The time evolution of the filament diameter in
the EC regime is then expressed in terms of the extensional relaxation time
$\lambda_{\mathrm{E}}~[\mathrm{s}]$.
\begin{equation}
D(t)
\propto
\exp\left(
-\frac{t}{3\lambda_{\mathrm{E}}}
\right).
\label{eq:ec_decay}
\end{equation}
\begin{table}[!b]
\centering
\setlength{\belowcaptionskip}{6pt}
\caption{Polymer-concentration conditions and experimental extensional relaxation times for PEO with weight-average molecular weight $M_{\mathrm{w}}=1.0\times10^6~\mathrm{g/mol}$. Here, $c$ is the polymer concentration, $c^{\ast}$ is the overlap concentration, and $\lambda_{\mathrm{E}}^{\mathrm{Exp}}$ is the experimental extensional relaxation time. The relaxation times are from DOD measurements.\cite{matsuda2025extensional} Bold entries identify the representative low-, medium-, and high-concentration conditions.}
\renewcommand{\arraystretch}{1.25}
\setlength{\tabcolsep}{3pt}
\begin{ruledtabular}
\begin{tabular}{cccc}
\noalign{\vskip2pt}
$c$ [wt.\%] & $c/c^{\ast}$ [-] & $\lambda_{\mathrm{E}}^{\mathrm{Exp}}$ [ms] & Condition \\[3pt]
\hline
\noalign{\vskip3pt}
$5.0\times10^{-5}$ & $2.9\times10^{-4}$ & 0.0236 & -- \\
$\bm{1.0\times10^{-4}}$ & $\bm{5.7\times10^{-4}}$ & $\bm{0.0250}$ & \textbf{Low} \\
$2.5\times10^{-4}$ & $1.4\times10^{-3}$ & 0.0303 & -- \\
$5.0\times10^{-4}$ & $2.9\times10^{-3}$ & 0.0376 & -- \\
$\bm{1.0\times10^{-3}}$ & $\bm{5.7\times10^{-3}}$ & $\bm{0.0593}$ & \textbf{Medium} \\
$2.5\times10^{-3}$ & $1.4\times10^{-2}$ & 0.129 & -- \\
$\bm{5.0\times10^{-3}}$ & $\bm{2.9\times10^{-2}}$ & $\bm{0.199}$ & \textbf{High} \\
\noalign{\vskip2pt}
\end{tabular}
\end{ruledtabular}
\label{tab:concentration}
\end{table}

\begin{table}[!b]
\centering
\setlength{\belowcaptionskip}{6pt}
\caption{Values of the finite extensibility parameter $L^2$ used at every polymer concentration. Literature estimates for PEO with $M_{\mathrm{w}}=1.0\times10^6~\mathrm{g/mol}$ are listed with their estimation bases and references. Dashes denote additional parameter-sweep values. The same eight values were used for all seven concentrations. Boldface marks the reference value.}
\begingroup

\setlength{\tabcolsep}{3pt}
\renewcommand{\arraystretch}{1.25}
\begin{ruledtabular}
\begin{tabular}{lll}
\noalign{\vskip2pt}
$L^2$ [-] & Basis for $L^2$ selection & Reference \\[3pt]
\hline
\noalign{\vskip3pt}
1450 & \parbox[t]{0.43\columnwidth}{\raggedright\strut Contour length and equilibrium chain size\strut} & \parbox[t]{0.34\columnwidth}{\raggedright\strut Calabrese et al.\cite{calabrese2024stretch}\strut} \\
2000 & -- & -- \\
2500 & -- & -- \\
\textbf{3720} & \parbox[t]{0.43\columnwidth}{\raggedright\strut Kuhn-segment number and solvent quality\strut} & \parbox[t]{0.34\columnwidth}{\raggedright\strut Dinic and Sharma\cite{dinic2020flexibility}\strut} \\
5000 & -- & -- \\
7000 & -- & -- \\
10000 & -- & -- \\
13700 & \parbox[t]{0.43\columnwidth}{\raggedright\strut Chain-bond statistics and coil swelling in water\strut} & \parbox[t]{0.34\columnwidth}{\raggedright\strut Campo-Dea{\~n}o and Clasen\cite{campodeano2010srm}\strut} \\
\noalign{\vskip2pt}
\end{tabular}
\end{ruledtabular}
\endgroup
\label{tab:l2}
\end{table}

In the experiments using the DOD method, the extensional relaxation time $\lambda_{\mathrm{E}}^{\mathrm{Exp}}$ is obtained by
fitting Eq.~(\ref{eq:ec_decay}) to the filament diameter in the EC regime.\cite{matsuda2025extensional} In
this study, this experimental value was prescribed as the FENE-P model relaxation time $\lambda$, and
$\lambda_{\mathrm{E}}^{\mathrm{Sim}}$ was also evaluated from the simulated mean filament diameter $D(t)$
using the same equation. The EC interval was selected using the same criteria as those used for the corresponding DOD
experiments: the extensional strain rate was approximately constant, and the exponential diameter-decay fit
yielded a coefficient of determination that satisfied $R^2\geq0.996$.\cite{matsuda2025extensional} This approach of
using an experimental value as the model input and reevaluating the relaxation time from the simulation results
was used in the numerical simulations of the LD method.\cite{yamamoto2024}

\subsection{Solution properties and model-parameter selection}
\label{sec:solution_parameters}

To match the experiments using the DOD method\cite{matsuda2025extensional}, this study considered aqueous solutions of PEO
(weight-average molecular weight, $M_{\mathrm{w}}=1.0\times10^6~\mathrm{g/mol}$) at polymer concentrations of
$c=5.0\times10^{-5}$--$5.0\times10^{-3}~\mathrm{wt.\%}$. Table~I lists the concentrations and extensional
relaxation times $\lambda_{\mathrm{E}}^{\mathrm{Exp}}$ used as model inputs. Table II lists the values of
the finite extensibility parameter $L^2$ and the rationale for their selection.

The polymer concentrations $c$ examined herein were compared with the overlap concentration $c^{\ast}$ at which
the polymer coils begin to overlap. The overlap concentration $c^{\ast}$ is calculated from the intrinsic
viscosity using the following equation:
\begin{equation}
c^{\ast}=\frac{1}{[\eta]}.
\label{eq:overlap_concentration}
\end{equation}
Here, $[\eta]~[\mathrm{mL/g}]$ is the intrinsic viscosity. For $M_{\mathrm{w}}~[\mathrm{g/mol}]$,
the Mark--Houwink--Sakurada relationship for PEO in water is given by\cite{tirtaatmadja2006drop}
\begin{equation}
[\eta]=0.072M_{\mathrm{w}}^{0.65}.
\label{eq:mark_houwink}
\end{equation}
Converting $c^{\ast}~[\mathrm{g/mL}]$ obtained from Eq.~(\ref{eq:overlap_concentration}) to the mass percentage
assuming a solution density of $1.0~\mathrm{g/mL}$ yielded $c^{\ast}\simeq0.175~\mathrm{wt.\%}$ for
PEO with $M_{\mathrm{w}}=1.0\times10^6~\mathrm{g/mol}$.

All seven concentrations lie in a very dilute regime satisfying $c/c^{\ast}\ll1$. In the following, three
concentrations within the range, $c=1.0\times10^{-4}$, $1.0\times10^{-3}$, and
$5.0\times10^{-3}~\mathrm{wt.\%}$, are selected as the representative
low-, medium-, and high-concentration cases, respectively. These designations indicate relative categories
within the concentration range examined in this study.
Across all seven concentrations, the experimental extensional relaxation time
$\lambda_{\mathrm{E}}^{\mathrm{Exp}}$ increased monotonically with the concentration from $0.0236$ to
$0.199~\mathrm{ms}$.\cite{matsuda2025extensional}

The density $\rho_{\mathrm{l}}$ of the liquid phase, that is, the aqueous PEO solution, was set to
$1000~\mathrm{kg/m^3}$ for all concentrations. For the surface tension $\Gamma$, we referred to the value of
$71.5\pm0.7~\mathrm{mN/m}$ reported for the solutions considered, and set it to
$71.5~\mathrm{mN/m}$ for all concentrations.\cite{matsuda2025extensional} The zero-shear viscosity of the
liquid phase, $\eta_0$, is expressed as the sum of the solvent viscosity $\eta_{\mathrm{l,s}}$ and polymer
contribution to the viscosity $\eta_{\mathrm{l,p}}$ as follows:
\begin{equation}
\eta_0
=
\eta_{\mathrm{l,s}}+\eta_{\mathrm{l,p}}.
\end{equation}
The dimensionless solvent viscosity ratio $\beta$ is defined as the ratio of solvent viscosity to
zero-shear viscosity, as follows: \cite{bird1987dynamics}
\begin{equation}
\beta
=
\frac{\eta_{\mathrm{l,s}}}{\eta_0}.
\end{equation}
In the corresponding experiments, the zero-shear viscosity of the aqueous PEO solution was
$1.0~\mathrm{mPa{\cdot}s}$, which was comparable to that of water.\cite{matsuda2025extensional} Because no clear
concentration-dependent differences were observed in the measured zero-shear viscosities, this representative
value was used for $\eta_0$ at all concentrations in this study. The solvent viscosity ratio was set to
$\beta=0.9$ to account for the polymer contribution, while maintaining a zero-shear viscosity comparable to
that of water. This viscosity ratio was used for all concentrations. At each concentration, the input relaxation time was
held constant to isolate the effects of the finite extensibility parameter $L^2$.
With these settings, the solvent viscosity and polymer contribution to the viscosity are given by the
following expressions, respectively:
\begin{align}
\eta_{\mathrm{l,s}}
&=
\beta\eta_0
=
0.9~\mathrm{mPa{\cdot}s}, \\
\eta_{\mathrm{l,p}}
&=
(1-\beta)\eta_0
=
0.1~\mathrm{mPa{\cdot}s}.
\end{align}

The finite extensibility parameter $L^2$ represents the upper limit of the polymer chain stretch relative to the
equilibrium state and governs the increase in polymer stress associated with chain stretching. Even when the
model input relaxation time is fixed, the choice of $L^2$ can alter the filament-thinning behavior, making it
important when comparing experimental and simulated thinning. The selection of $L^2$ was based on
the estimates obtained using Eq.~(\ref{eq:fene_p_l2}). These estimates require both the maximum end-to-end
distance and the equilibrium root-mean-square end-to-end distance. Estimates of these distances reflect assumptions regarding
the molecular structure and spatial extent of the chain in the solvent. Indeed, different estimates have
been reported, even for PEO with a weight-average molecular weight of
$M_{\mathrm{w}}=1.0\times10^6~\mathrm{g/mol}$.\cite{dinic2020flexibility,calabrese2024stretch,campodeano2010srm}
Table~\ref{tab:l2} summarizes the estimates reported in the literature and the basis of these estimates.
Calabrese et al.\cite{calabrese2024stretch} estimated the polymer extensibility from the contour length and
equilibrium root-mean-square end-to-end distance; the reported value of $L=38.1$ for PEO with
$M_{\mathrm{w}}=1.0\times10^6~\mathrm{g/mol}$ corresponds to $L^2\approx1450$. Campo-Dea{\~n}o and
Clasen\cite{campodeano2010srm} estimated $L^2\approx13700$ from chain bond statistics, accounting for
polymer-coil swelling in water. In
this study, we evaluated the concentration dependence with $L^2=3720$, the estimate of Dinic and Sharma
based on the number of Kuhn segments and solvent quality,\cite{dinic2020flexibility} as the reference value.

\begin{figure*}[!tp]
\centering
\includegraphics[width=17cm,height=0.80\textheight,keepaspectratio]{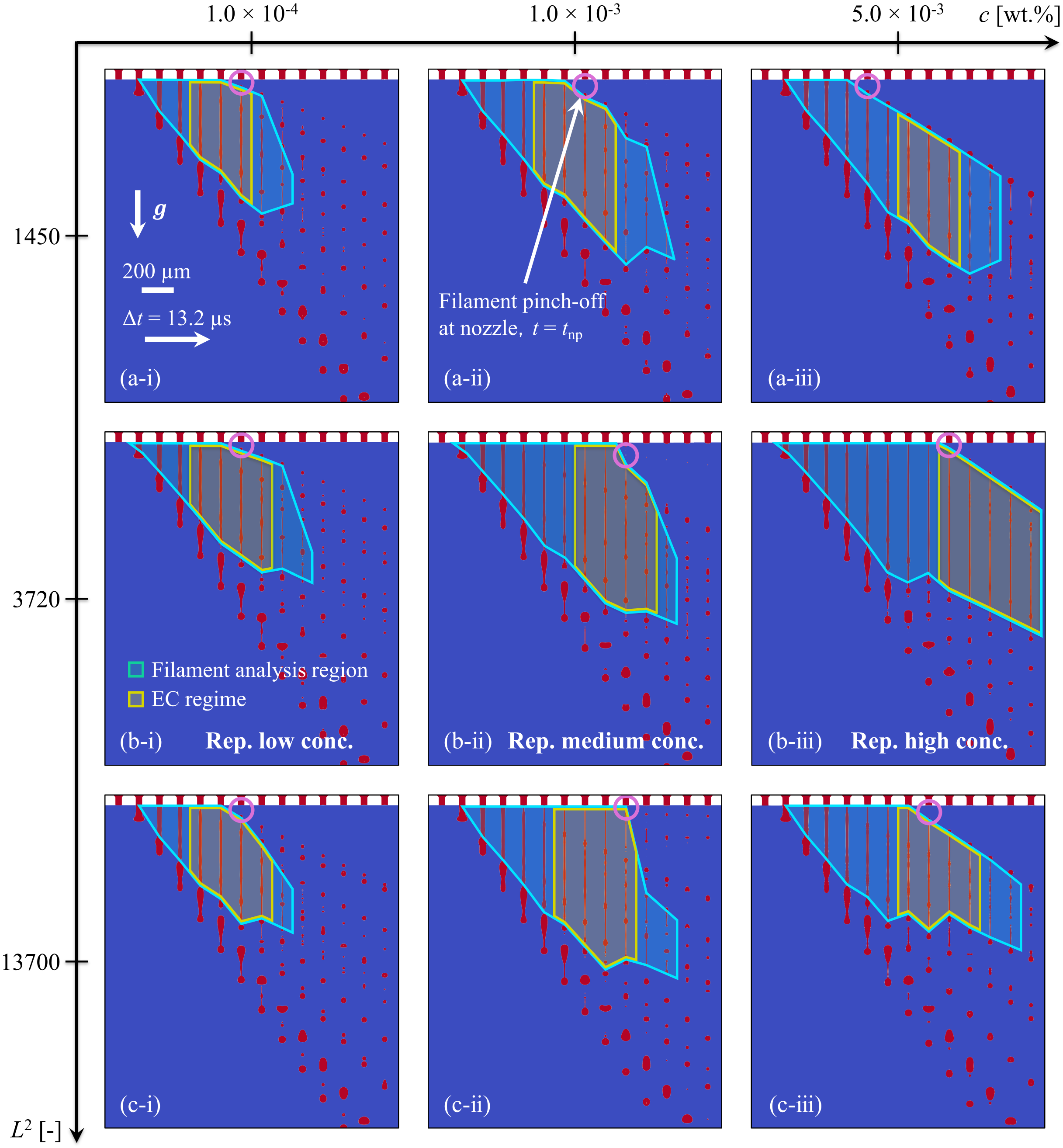}
\caption{Filament evolution. Rows (a)--(c), from top to bottom, show $L^2=1450$, 3720, and 13700, respectively. Columns (i)--(iii), from left to right, show $c=1.0\times10^{-4}$, $1.0\times10^{-3}$, and $5.0\times10^{-3}~\mathrm{wt.\%}$, respectively. Successive snapshots in each panel are separated by $13.2~\upmu\mathrm{s}$. Pink circles mark the locations where the filament separates from the liquid inside the nozzle; the corresponding time is denoted by $t_{\mathrm{np}}$. In each panel, the cyan outline marks the filament-analysis region, and the yellow outline marks its EC interval. The downward arrow labeled $g$ indicates gravity; the 200-$\upmu\mathrm{m}$ scale bar is shown in the upper-left panel.}
\label{fig:dmin}
\end{figure*}

Eight values of $L^2$ (Table~II), comprising estimates from the literature and additional values between them,
were applied to all seven concentrations, yielding 56 simulated conditions. For each concentration, the input
relaxation time $\lambda=\lambda_{\mathrm{E}}^{\mathrm{Exp}}$ was fixed and only $L^2$ was varied to
compare the effects of finite extensibility on each evaluated quantity.

\section{Results and Discussion}

This section examines the effects of the polymer concentration and finite extensibility on filament thinning,
nozzle pinch-off, and filament breakup. First, we compared the ejected liquid shapes for three representative
polymer concentrations $c$ and three values of the finite extensibility parameter $L^2$ and then evaluated the
concentration dependence of the filament diameter and extensional relaxation time at the reference value
$L^2=3720$. Subsequently, we examined the effects of the finite extensibility on the extensional relaxation time,
nozzle pinch-off time, droplet count, polymer chain stretch, and polymer stress.

\subsection{Filament evolution at representative polymer concentrations}

Figure~\ref{fig:dmin} shows the filament shapes at values of the finite extensibility parameter $L^2=1450$,
3720, and 13700 for the representative low-, medium-, and high-concentration conditions ($c=1.0\times10^{-4}$,
$1.0\times10^{-3}$, and $5.0\times10^{-3}~\mathrm{wt.\%}$, respectively). In each panel, the time advances in
increments of $\Delta t=13.2~\upmu\mathrm{s}$. The pink circles mark the locations at which the filaments were separated
from the liquid inside the nozzle, and the corresponding time was defined as the nozzle pinch-off time
$t_{\mathrm{np}}$. In all panels, the cyan and yellow outlines indicate the filament analysis region and the EC
interval within it, respectively.

\Needspace{4\baselineskip}
Under all the conditions, the ejected liquid formed a filament connecting the leading droplet to the nozzle, and
necks and satellite droplets appeared as the filaments stretched and thinned. We first examine
how filament shape varies with concentration at the reference value $L^2=3720$ in
Figs.~\ref{fig:dmin}(b-i)--(b-iii). At the representative low concentration (Fig.~\ref{fig:dmin}(b-i)),
breakup occurred at several locations along the filament at an earlier stage than at the representative medium
and high concentrations. In contrast, at representative medium and high concentrations,
shown in Figs.~\ref{fig:dmin}(b-ii) and (b-iii), a thin filament remains intact until later and separation from
the nozzle is also delayed. In addition, the number of satellite droplets observed after the breakup tends to
decrease with increasing concentration. These concentration dependencies of filament lifetime and satellite
droplet counts were observed in the corresponding experiments using the DOD method.\cite{matsuda2025extensional} The elastic
stress associated with polymer chain stretching resists and delays capillary-driven thinning and
breakup.\cite{matsuda2024development} In the present simulations, the longer model relaxation time prescribed
at higher concentrations is considered to slow the relaxation of the chain deformation, allowing this elastic
contribution to persist. This persistence is considered to contribute to a longer filament lifetime. The
time evolution of this stress is examined in Sec.~\ref{sec:stress_nonuniformity}, focusing on its increase
from the initial stage of ejection to nozzle pinch-off and its persistence after detachment.

During thinning and breakup, a beads-on-a-string (BOAS) structure,\cite{clasen2006beads} in
which thin filaments connect the droplets, formed, and the droplets separated as the filaments broke. This
process was observed at all three representative concentrations. However, the times at which the BOAS structure
formed and filaments broke differed among the conditions.

\begin{figure}[!b]
\centering
\includegraphics[width=\singlefigwidth]{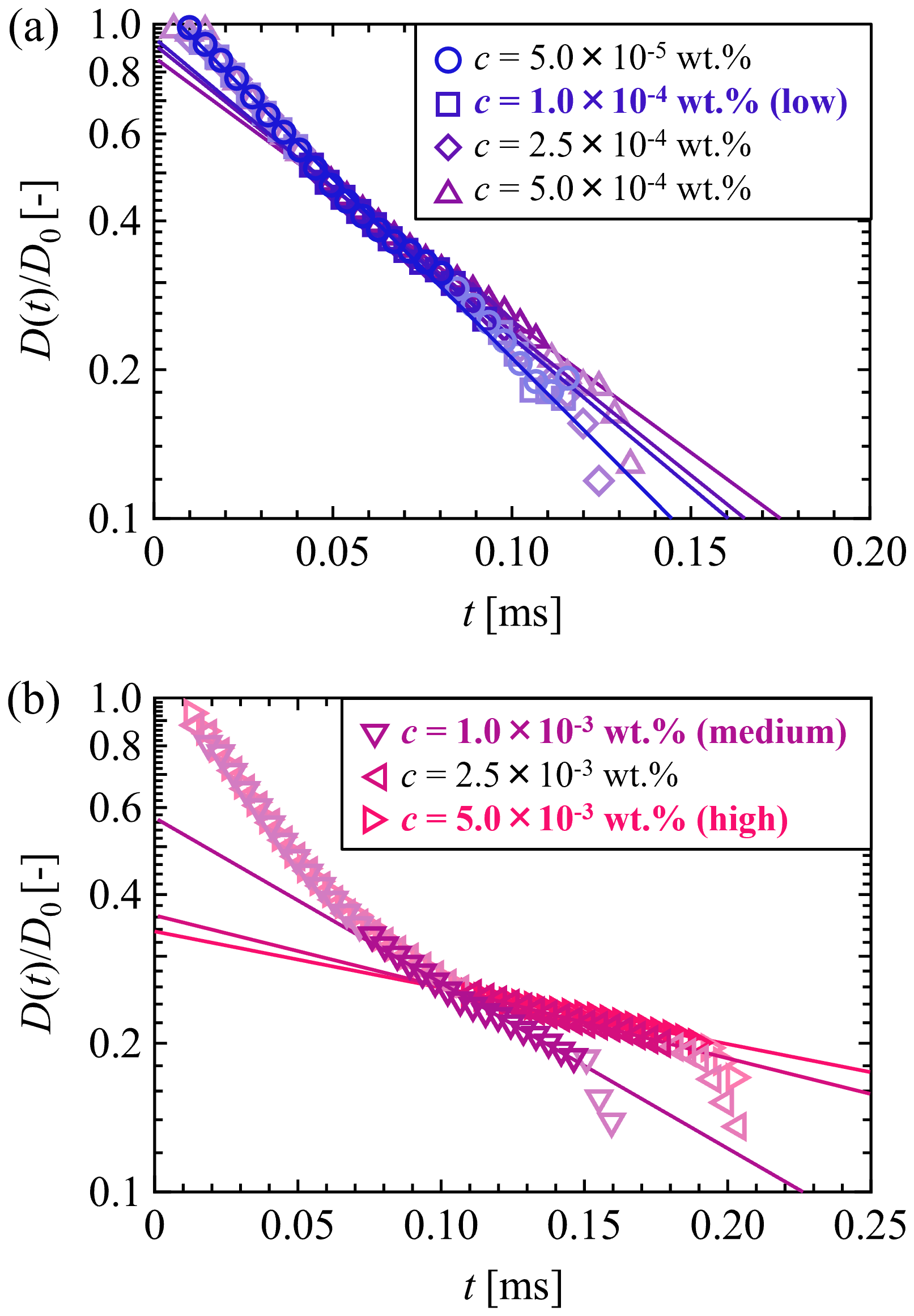}
\caption{Normalized filament diameter $D(t)/D_0$ versus time $t$ at $L^2=3720$ for all seven concentrations, where $D_0$ is the nozzle diameter. The vertical axis is logarithmic. Time is measured from the start of ejection ($t=0$). (a) shows $c=5.0\times10^{-5}$--$5.0\times10^{-4}~\mathrm{wt.\%}$ and (b) shows $c=1.0\times10^{-3}$--$5.0\times10^{-3}~\mathrm{wt.\%}$. Solid curves are fits of Eq.~(\ref{eq:ec_decay}) to the EC-regime data, from which $\lambda_{\mathrm{E}}^{\mathrm{Sim}}$ is obtained. Darker shades indicate the EC regime, and lighter shades indicate the periods before and after it. Bold, colored concentration labels in the legends identify the three representative conditions.}
\label{fig:compare_exp}
\end{figure}

Next, we compare the filament shapes at the three values of the finite extensibility parameter $L^2$ in each column of
Fig.~\ref{fig:dmin}, where the concentration was fixed. At the representative low concentration in
Figs.~\ref{fig:dmin}(a-i), (b-i), and (c-i), no substantial differences were observed in thinning and breakup
processes. At the representative medium concentration shown in Figs.~\ref{fig:dmin}(a-ii), (b-ii), and (c-ii),
nozzle detachment tends to occur slightly later, and the thin filament tends to persist longer as
$L^2$ increases. However, at the representative high concentration (Figs.~\ref{fig:dmin}(a-iii), (b-iii), and (c-iii)),
the filament extended to greater lengths at $L^2=1450$ and 3720, whereas the axial extent was
relatively short at $L^2=13700$. Numerical simulations of continuous jets have reported a tendency for elastic
stress to increase, thinning to be delayed, and filaments to become longer as $L^2$
increases.\cite{zinelis2024transition} The differences in filament shape at the representative high
concentration in the present study do not follow this monotonic trend. As the model relaxation time and
ejection conditions were fixed at a given concentration, these differences in filament shape reflected the
effects of finite extensibility. Below, we first compare the concentration dependence of the mean filament
diameter $D(t)$ at the reference value $L^2=3720$. We then quantitatively examine the effects of finite extensibility.

\setlength{\textfloatsep}{14pt plus 2pt minus 2pt}
\setlength{\dbltextfloatsep}{14pt plus 2pt minus 2pt}
\Needspace{5\baselineskip}

\subsection{Polymer-concentration dependence of filament thinning and extensional relaxation time}
\label{sec:concentration_dependence}

We quantitatively evaluated concentration-dependent differences in filament thinning and determined the
extensional relaxation times. Figure~\ref{fig:compare_exp} illustrates the time evolution of the normalized filament
diameter $D(t)/D_0$ for all seven concentrations at the reference finite extensibility parameter $L^2=3720$ on
semilogarithmic plots. Panel (a) shows the four conditions for
$c=5.0\times10^{-5}$--$5.0\times10^{-4}~\mathrm{wt.\%}$, and panel (b) shows the three conditions at
$c=1.0\times10^{-3}$--$5.0\times10^{-3}~\mathrm{wt.\%}$. The solid curves are fits of the exponential decay
expression, Eq.(\ref{eq:ec_decay}), to the diameter data in the EC regime for each concentration; from these fits,
the extensional relaxation time $\lambda_{\mathrm{E}}^{\mathrm{Sim}}$ is obtained. Darker shades indicate the EC regime, and lighter shades indicate the periods before and after it.

At each concentration, an EC regime was observed in which the filament diameter $D(t)/D_0$ decreased
exponentially. As the polymer concentration increased, $D(t)/D_0$ decreased more slowly and the filament
persisted for longer. In Fig.~\ref{fig:compare_exp}(b), the curves nearly overlapped during the initial
stage of ejection, then diverged as concentration-dependent differences in diameter became more
pronounced later. In contrast, the filament-diameter curves at
$c=5.0\times10^{-5}$ and $1.0\times10^{-4}~\mathrm{wt.\%}$ in Fig.~\ref{fig:compare_exp}(a) almost overlap.
The experimental extensional relaxation times $\lambda_{\mathrm{E}}^{\mathrm{Exp}}$ prescribed as model inputs
for these two conditions were $0.0236$ and $0.0250~\mathrm{ms}$, respectively, which were similar. The
corresponding experiments also reported similar filament shapes during flight under the three conditions at
$c\leq2.5\times10^{-4}~\mathrm{wt.\%}$, including these two conditions.\cite{matsuda2025extensional} In those
experiments, the time evolution of the filament diameter is nearly identical, particularly for the two
lowest concentrations, and the weak concentration dependence of thinning was attributed to the small number of
polymer chains. In the present simulations, similar thinning behavior was observed in this concentration
range, corresponding to similar input relaxation times.

\begin{figure}[!tbp]
\centering
\includegraphics[width=\singlefigwidth]{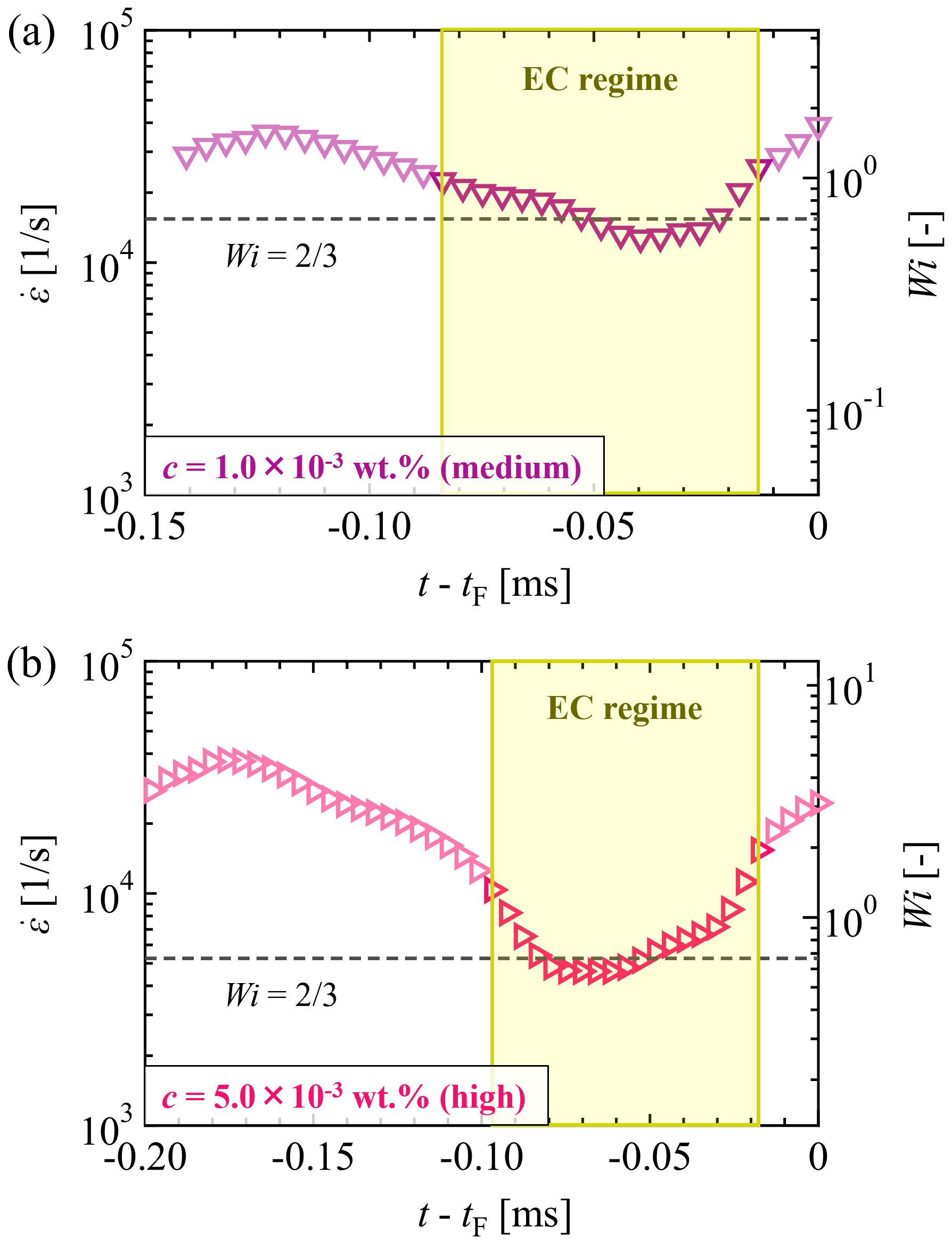}
\caption{Extensional strain rate $\dot{\varepsilon}$ (left axis) and Weissenberg number $\mathit{Wi}=\lambda_{\mathrm{E}}^{\mathrm{Sim}}\dot{\varepsilon}$ (right axis) versus shifted time $t-t_{\mathrm{F}}$ [ms] at $L^2=3720$: (a) $c=1.0\times10^{-3}~\mathrm{wt.\%}$ and (b) $c=5.0\times10^{-3}~\mathrm{wt.\%}$. Here, $t_{\mathrm{F}}$ is the last time at which filament-diameter data are available. Both vertical axes are logarithmic. The yellow band marks the EC regime, and the dashed line marks $\mathit{Wi}=2/3$. Darker shades indicate the EC regime, and lighter shades indicate the periods before and after it.}
\label{fig:strain_rate_wi}
\end{figure}

Next, to relate the temporal decay of the filament diameter to the extensional strain
rate in the EC regime, we calculated the extensional strain rate $\dot{\varepsilon}$ from the mean filament
diameter $D(t)$ using Eq.~(\ref{eq:extension_rate}). Figures~\ref{fig:strain_rate_wi}(a) and (b) show the
dimensional extensional strain rate $\dot{\varepsilon}$ and dimensionless Weissenberg number
$\mathit{Wi}=\lambda_{\mathrm{E}}^{\mathrm{Sim}}\dot{\varepsilon}$ for a representative medium concentration
($c=1.0\times10^{-3}~\mathrm{wt.\%}$) and high concentration ($c=5.0\times10^{-3}~\mathrm{wt.\%}$),
respectively. Left and right vertical axes are logarithmic for each panel. The yellow bands in both
panels show the EC regimes in which the extensional relaxation time was evaluated from the exponential
decay of the diameter data. Darker shades indicate the EC regime, and lighter shades indicate the periods before and after it. The horizontal coordinate $t-t_{\mathrm{F}}$ is the time relative to the last time at
which diameter data are available, $t_{\mathrm{F}}~[\mathrm{s}]$. The time $t_{\mathrm{F}}$ differs from the nozzle
pinch-off time $t_{\mathrm{np}}$. The exponential diameter-decay expression in Eq.~(\ref{eq:ec_decay}) and
the definition of the extensional strain rate in Eq.~(\ref{eq:extension_rate}) give
$\dot{\varepsilon}=2/(3\lambda_{\mathrm{E}}^{\mathrm{Sim}})$, or equivalently, $\mathit{Wi}=2/3$ over an
interval in which exponential decay holds.\cite{entov1997effect,Anna2001} The dashed lines in the figure
indicate this value.

At both concentrations, the extensional strain rate $\dot{\varepsilon}$ during the initial ejection stage
is greater than that in the EC regime, indicating that the filament is initially strongly stretched. The
extensional strain rate decreases, reaches a minimum within the yellow interval, and subsequently
increases. This evolution has also been observed in the DOD
experiments\cite{matsuda2024development,matsuda2025extensional} and is consistent with a transition from
strong initial stretching to the EC regime, where the elastic stress resists capillary-driven thinning. Near
the minimum, $\mathit{Wi}$ was close to $2/3$, particularly at the representative high concentration. Because
$\lambda_{\mathrm{E}}^{\mathrm{Sim}}$ was evaluated from the same diameter data, this correspondence indicates
consistency with the exponential diameter-decay expression. The lower extensional strain rate at
the representative high concentration than that at the representative medium concentration also corresponds to the relationship
$\dot{\varepsilon}=2/(3\lambda_{\mathrm{E}}^{\mathrm{Sim}})$. Here, the EC regime is the interval
which characterizes the time evolution of the mean filament diameter. Its relationship with local thinning is
examined in Secs.~\ref{sec:stretch_nonuniformity} and \ref{sec:stress_nonuniformity} by considering the
spatial distributions of chain stretching and stress.

\begin{figure}[!tbp]
\centering
\includegraphics[width=\singlefigwidth]{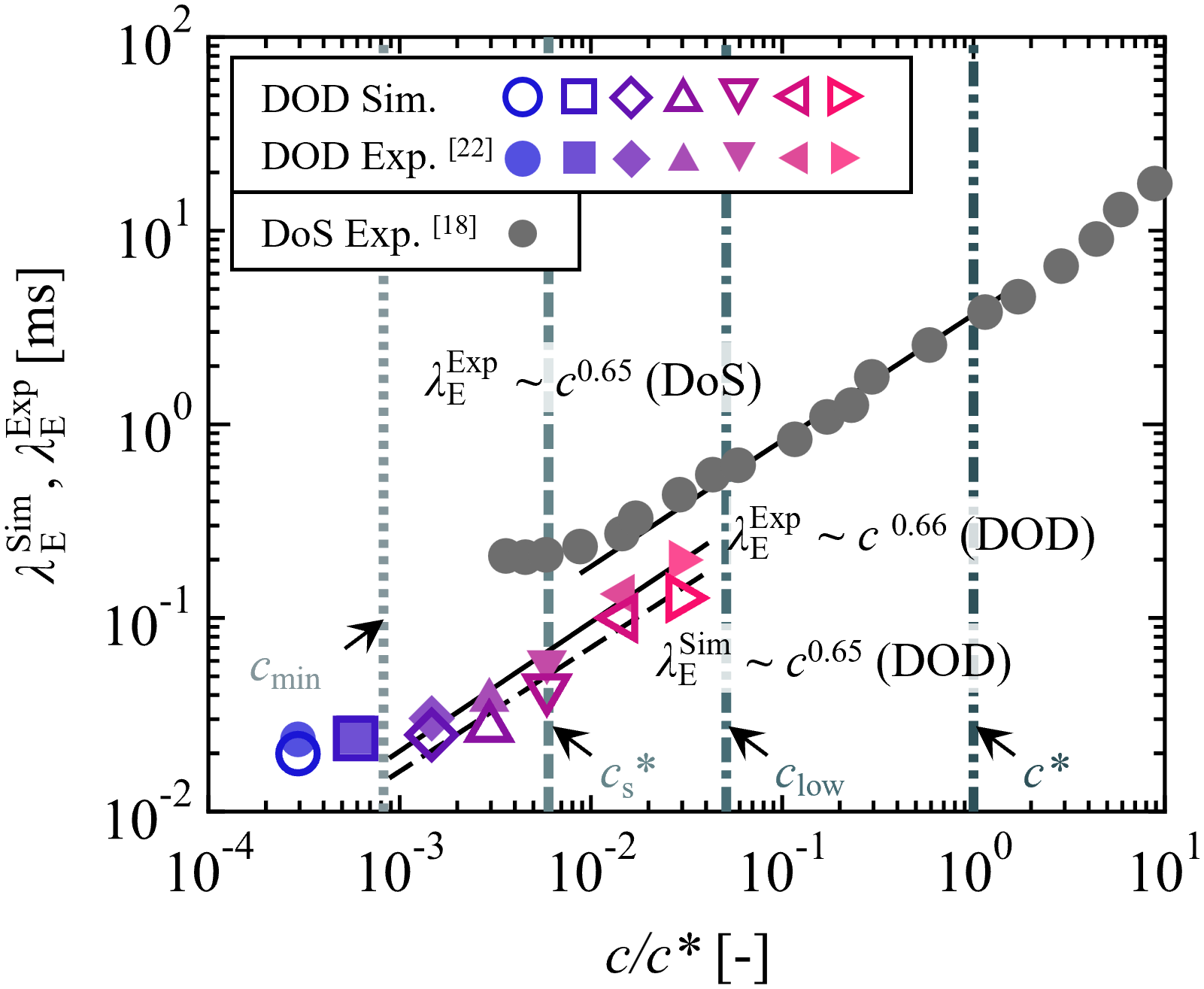}
\caption{Extensional relaxation time $\lambda_{\mathrm{E}}$ versus normalized polymer concentration $c/c^{\ast}$, where $c^{\ast}$ is the equilibrium-coil overlap concentration. The present simulations cover $c=5.0\times10^{-5}$--$5.0\times10^{-3}~\mathrm{wt.\%}$. Both axes are logarithmic. Open colored symbols show the present DOD numerical results at $L^2=3720$, filled colored symbols show DOD measurements,\cite{matsuda2025extensional} and filled gray circles show DoS measurements.\cite{dinic2015extensional} Solid lines show power-law fits to the DOD and DoS data, and the dashed line shows the fit to the present numerical results. The DOD experimental and numerical fits use the five concentrations $c=2.5\times10^{-4}$--$5.0\times10^{-3}~\mathrm{wt.\%}$, giving exponents of approximately 0.66 and 0.65, respectively. Vertical dotted, dashed, dash-dotted, and double-dash-dotted lines mark $c_{\min}$ (lower limit for elastic effects), $c_{\mathrm{s}}^{\ast}$ (stretched-chain overlap), $c_{\mathrm{low}}$ (elastic-force criterion), and $c^{\ast}$, respectively.}
\label{fig:field_u_p}
\end{figure}

We quantitatively compare the experimental results\cite{matsuda2025extensional,dinic2015extensional} and
numerical results for the concentration dependence of the extensional relaxation time.
Figure~\ref{fig:field_u_p} shows the relationship between the polymer concentration normalized by the
equilibrium coil overlap concentration, $c/c^{\ast}$, and extensional relaxation time
$\lambda_{\mathrm{E}}$ in a log-log plot for all seven simulated concentrations
($c=5.0\times10^{-5}$--$5.0\times10^{-3}~\mathrm{wt.\%}$) at the reference finite extensibility parameter
$L^2=3720$ in addition to the experimental results.

Open colored symbols denote the present numerical results, filled colored symbols denote the corresponding DOD
measurements,\cite{matsuda2025extensional} and the filled gray circles denote the results from DoS
rheometry.\cite{dinic2015extensional} Four reference concentrations associated with
polymer-chain interactions and elastic responses, $c_{\min}$, $c_{\mathrm{s}}^{\ast}$, $c_{\mathrm{low}}$, and
$c^{\ast}$, are marked by dotted, dashed, dash-dotted, and double dash-dotted lines, respectively.
Table~\ref{tab:reference_concentrations} summarizes the physical meaning of these reference concentrations
and the normalized concentrations shown in Fig.~\ref{fig:field_u_p}. The quantity $c_{\min}$ is the
concentration at which the polymer stress becomes comparable to the solvent viscous stress when the polymer
chains are nearly fully stretched, and serves as a theoretical concentration criterion for identifying
the elastic contribution to capillary thinning. This criterion differs from the lower measurement limit imposed by
the resolution of the imaging system.\cite{clasen2006dilute} The quantity $c_{\mathrm{s}}^{\ast}$ is the
overlap concentration of stretched polymer chains,\cite{clasen2006dilute} and $c_{\mathrm{low}}$ is a proposed
concentration criterion at which elastic forces exceed viscous forces as the chains begin to
stretch.\cite{campodeano2010srm} The quantity $c^{\ast}$ denotes the concentration at which polymer coils in
the equilibrium states begin to overlap.\cite{matsuda2025extensional}

\begin{table}[!tb]
\centering
\begin{minipage}{\columnwidth}
\setlength{\belowcaptionskip}{6pt}
\caption{Reference concentrations used in Fig.~\ref{fig:field_u_p}. Dimensional values are converted using the plot normalization $c^{\ast}=0.175~\mathrm{wt.\%}$.}
\label{tab:reference_concentrations}
\begingroup

\setlength{\tabcolsep}{3pt}
\renewcommand{\arraystretch}{1.25}
\newcommand{\refconcSymbol}[1]{\parbox[t]{0.135\linewidth}{\centering\strut#1\strut}}
\newcommand{\refconcMeaning}[1]{\parbox[t]{0.295\linewidth}{\raggedright\strut#1\strut}}
\newcommand{\refconcValue}[1]{\parbox[t]{0.22\linewidth}{\centering\strut#1\strut}}
\begin{ruledtabular}
\begin{tabular}{llll}
\noalign{\vskip2pt}
\refconcSymbol{Symbol} & \refconcMeaning{Criterion} & \refconcValue{$c$ [wt.\%]} & \refconcValue{$c/c^{\ast}$ [-]} \\[3pt]
\hline
\noalign{\vskip3pt}
\refconcSymbol{$c_{\min}$} & \refconcMeaning{Elastic-effect threshold} & \refconcValue{$1.4\times10^{-4}$} & \refconcValue{$8.0\times10^{-4}$} \\
\refconcSymbol{$c_{\mathrm{s}}^{\ast}$} & \refconcMeaning{Stretched-chain overlap} & \refconcValue{$1.0\times10^{-3}$} & \refconcValue{$5.7\times10^{-3}$} \\
\refconcSymbol{$c_{\mathrm{low}}$} & \refconcMeaning{Elastic-force criterion} & \refconcValue{$8.7\times10^{-3}$} & \refconcValue{$5.0\times10^{-2}$} \\
\refconcSymbol{$c^{\ast}$} & \refconcMeaning{Equilibrium-coil overlap} & \refconcValue{$0.175$} & \refconcValue{$1$} \\
\noalign{\vskip2pt}
\end{tabular}
\end{ruledtabular}
\endgroup
\end{minipage}
\end{table}

First, we consider the experimental extensional relaxation time $\lambda_{\mathrm{E}}^{\mathrm{Exp}}$. Both DoS
rheometry and DOD measurements showed that it was nearly constant at low concentrations and increased at
higher concentrations. For DOD measurements, the upper end of the concentration range over
which it remains constant is close to the theoretical lower concentration limit
$c_{\min}$.\cite{matsuda2025extensional} In the range where the extensional relaxation time increases with
concentration, the following power-law relationship holds\cite{dinic2015extensional,matsuda2025extensional}
\begin{equation}
\lambda_{\mathrm{E}}
\sim
c^m,
\label{eq:lambda_concentration_scaling}
\end{equation}
where $m$ is the dimensionless concentration scaling exponent. Extensional relaxation times
$\lambda_{\mathrm{E}}^{\mathrm{Sim}}$ obtained from the simulations were nearly constant at the two lowest
concentrations, with values of $0.020$ and $0.024~\mathrm{ms}$, and increased with the concentration at five
higher concentrations. The concentration-scaling exponents in this concentration range agreed closely:
$m\simeq0.66$ for the DOD measurements and $m\simeq0.65$ for the numerical results. For the absolute
relaxation times, the simulated values were slightly lower than the experimental values.
Differences in flow during filament formation associated with the modeled nozzle geometry and
the inlet velocity waveform may have contributed to this discrepancy. These effects remain a subject for future
investigation.

Next, we considered the concentration dependence observed in both the experiments and simulations in relation to the
reference concentrations for elastic response and chain overlap, as described above. The two lowest concentrations
lie at or below $c_{\min}$ or in its vicinity, whereas the five highest concentrations at which the extensional
relaxation time increases exceed $c_{\min}$. The five highest concentrations were below the
concentration criterion for the elastic response $c_{\mathrm{low}}$ and the equilibrium-coil overlap concentration
$c^{\ast}$. In contrast, their relationship with the stretched-chain overlap concentration
$c_{\mathrm{s}}^{\ast}$ depends on concentration. In experiments using the DOD method, the ability to evaluate
extensional properties, even at low concentrations, was attributed to the large Deborah number associated
with a small characteristic length and the formation of a cylindrical filament immediately after
ejection.\cite{matsuda2025extensional} Thus, the extensional relaxation time depends on concentration
even in a dilute concentration range, in which the chains do not overlap in their equilibrium states. In the
experiments, the hydrodynamic interactions associated with an increase in the effective size of the polymer chains
upon stretching were interpreted as contributing to this concentration
dependence.\cite{matsuda2025extensional}

\begin{figure}[!b]
\centering
\includegraphics[width=\singlefigwidth]{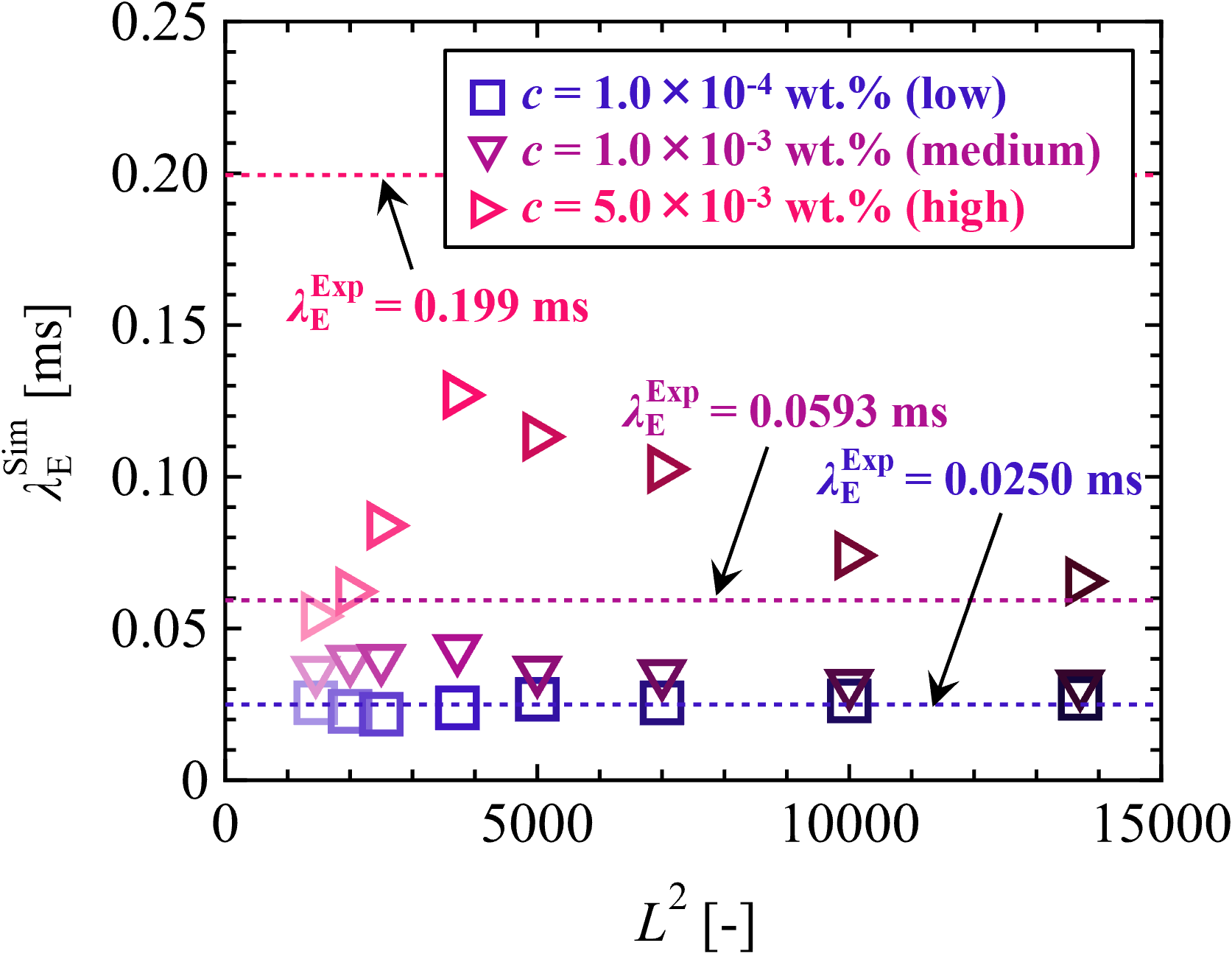}
\caption{Extensional relaxation time $\lambda_{\mathrm{E}}^{\mathrm{Sim}}$ versus finite extensibility parameter $L^2$ for representative low-, medium-, and high-concentration conditions ($c=1.0\times10^{-4}$, $1.0\times10^{-3}$, and $5.0\times10^{-3}~\mathrm{wt.\%}$, respectively). Values of $\lambda_{\mathrm{E}}^{\mathrm{Sim}}$ are obtained from EC-regime filament-diameter decay. Dotted lines mark the experimental values $\lambda_{\mathrm{E}}^{\mathrm{Exp}}=0.0250$, $0.0593$, and $0.199~\mathrm{ms}$ for the low-, medium-, and high-concentration conditions, respectively.}
\label{fig:field_tau}
\end{figure}

These results indicate that at the reference value $L^2=3720$, prescribing the DOD-measured extensional
relaxation time as the model input at each concentration allowed us to capture the transition from a nearly
concentration-independent response at low concentrations to a power-law increase in relaxation times
evaluated using the simulated diameter. The concentration-scaling exponent $m$ also agreed closely with the DOD experimental value, and the simulations reproduced the experimentally observed concentration dependence of the
extensional relaxation times.

\Needspace{7\baselineskip}
\subsection{Effect of finite extensibility on extensional relaxation time}
\label{sec:finite_relaxation}

We now focus on the effects of the finite extensibility parameter $L^2$ in addition to those of the polymer
concentration. First, we varied $L^2$ at each concentration to examine its effect on the extensional relaxation
time evaluated using the exponential expression for filament-diameter decay, Eq.~(\ref{eq:ec_decay}).
Figure~\ref{fig:field_tau} shows the extensional relaxation times $\lambda_{\mathrm{E}}^{\mathrm{Sim}}$ as
a function of $L^2$ for representative low-concentration ($c=1.0\times10^{-4}~\mathrm{wt.\%}$),
medium-concentration ($c=1.0\times10^{-3}~\mathrm{wt.\%}$), and high-concentration
($c=5.0\times10^{-3}~\mathrm{wt.\%}$) conditions. Dotted lines indicate experimental values
$\lambda_{\mathrm{E}}^{\mathrm{Exp}}$ at each concentration.

At representative low and medium concentrations, the variation in the extensional relaxation time
$\lambda_{\mathrm{E}}^{\mathrm{Sim}}$ with $L^2$ is smaller than that at the representative high
concentration. By contrast, at the representative high concentration, $\lambda_{\mathrm{E}}^{\mathrm{Sim}}$
first increases and then decreases as $L^2$ increases, reaching a peak at $L^2=3720$ among the eight
conditions examined. Thus, the differences in thinning due to finite extensibility were quantitatively reflected
in pronounced changes in the extensional relaxation time at the representative high concentration.

Numerical studies on the LD method have reported that the extensional relaxation time initially increases and
then levels off as the finite extensibility parameter $L^2$ increases.\cite{yamamoto2024} In contrast, at the
representative high concentration in the present study, a nonmonotonic response emerged when the input
relaxation time was held fixed. In the LD method, a filament is formed by supplying liquid quasistatically.
By contrast, in the DOD method, a filament is formed during a brief period of piezo-driven ejection and undergoes
unsteady thinning. This difference in filament formation may have contributed to the differences in the responses
to finite extensibility. The following sections trace the progression from ejection through
detachment and breakup, starting with a comparison of nozzle pinch-off time and droplet count. In
the subsequent Secs.~\ref{sec:stretch_nonuniformity} and \ref{sec:stress_nonuniformity}, we examine the relationship
between thinning behavior, polymer-chain stretch, and polymer stress.

\subsection{Effects of polymer concentration and finite extensibility on nozzle pinch-off time and droplet count}
\label{sec:breakup_metrics}

The preceding section showed that the extensional relaxation time $\lambda_{\mathrm{E}}^{\mathrm{Sim}}$ at the
representative high concentration varies nonmonotonically with the finite extensibility parameter $L^2$. In
this section, we evaluate the effects of polymer concentration and finite extensibility on the nozzle
pinch-off time and maximum droplet count. The 56 conditions comprised all combinations of the seven polymer concentrations,
$c=5.0\times10^{-5}$--$5.0\times10^{-3}~\mathrm{wt.\%}$, with the eight values of the finite extensibility
parameter $L^2$. We compared the normalized nozzle pinch-off time, $t_{\mathrm{np}}/\lambda_{\mathrm{E}}^{\mathrm{Exp}}$, and the maximum droplet count $N_{\mathrm{drop}}^{\max}$. Distinct droplets were identified and counted as separate connected liquid regions satisfying
$\alpha\geq0.5$. No additional size cutoff was imposed; the smallest fragments that can be counted
are limited by the grid resolution. We defined $N_{\mathrm{drop}}^{\max}~[-]$ as the maximum number of
droplets present simultaneously over a common evaluation period of $0$--$0.25~\mathrm{ms}$.
This value was used to compare droplet formation associated with filament breakup following ejection.
To compare
concentration conditions, we used the dimensionless experimental Deborah number, $De^{\mathrm{Exp}}$, defined as the ratio of
the experimentally obtained extensional relaxation time to the capillary time:
\begin{equation}
De^{\mathrm{Exp}}
=\frac{\lambda_{\mathrm{E}}^{\mathrm{Exp}}}
{\sqrt{\rho_{\mathrm{l}}R_0^3/\Gamma}},
\label{eq:de_exp}
\end{equation}
where $R_0~[\mathrm{m}]$, $\rho_{\mathrm{l}}~[\mathrm{kg/m^3}]$, and $\Gamma~[\mathrm{N/m}]$ denote the nozzle
radius, liquid-phase density (aqueous PEO solution), and surface tension.
As these quantities are held constant in this study, $De^{\mathrm{Exp}}$ varies with
the experimentally obtained extensional relaxation time.

\begin{figure}[!tbp]
\centering
\includegraphics[width=\singlefigwidth]{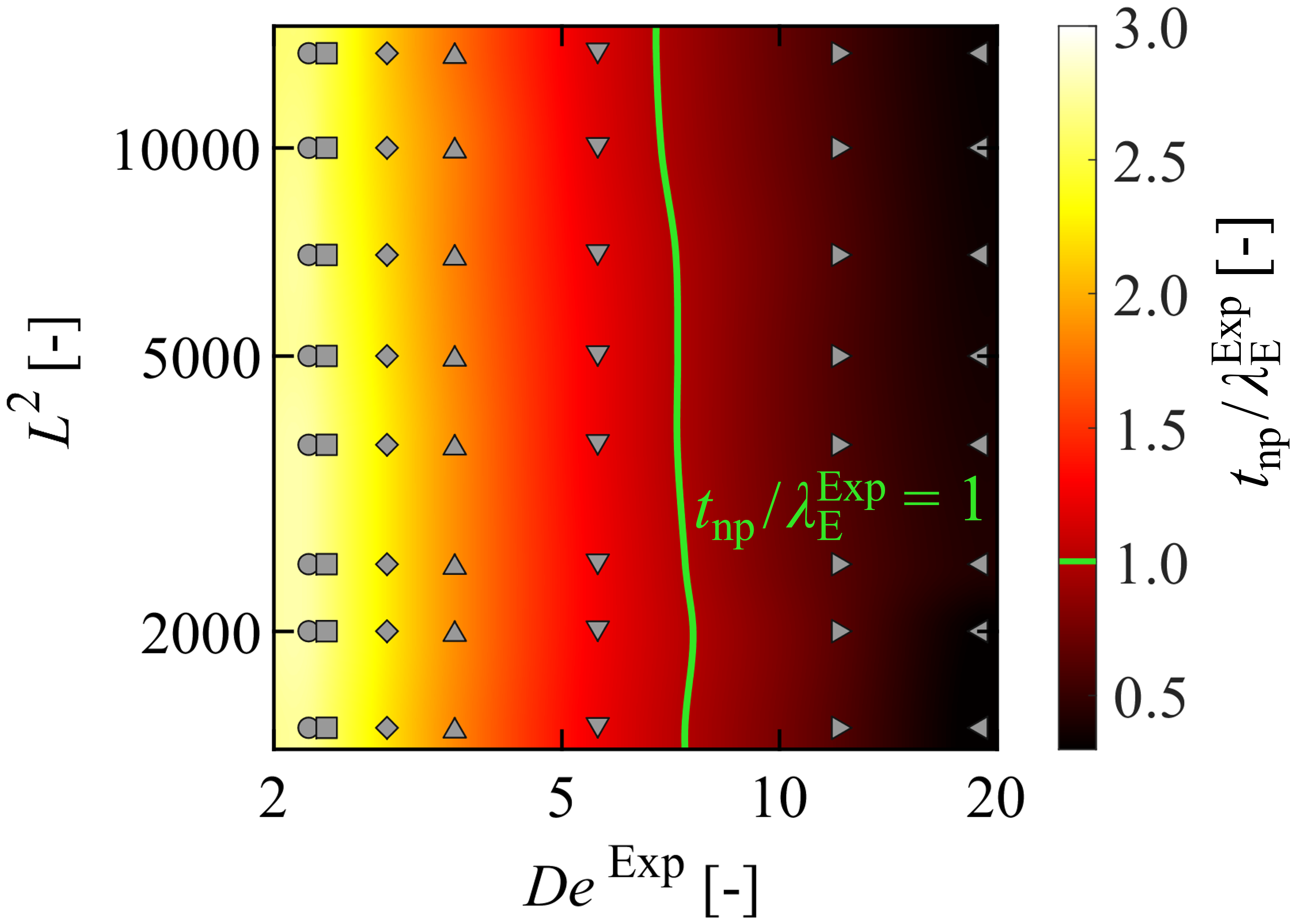}
\caption{Normalized nozzle pinch-off time $t_{\mathrm{np}}/\lambda_{\mathrm{E}}^{\mathrm{Exp}}$ as a function of $De^{\mathrm{Exp}}$ (horizontal axis) and $L^2$ (vertical axis); both axes are logarithmic. Here, $t_{\mathrm{np}}$ is the time at which the filament detaches from the liquid inside the nozzle, and $De^{\mathrm{Exp}}$ is defined by Eq.~(\ref{eq:de_exp}). The green contour marks $t_{\mathrm{np}}/\lambda_{\mathrm{E}}^{\mathrm{Exp}}=1$. Symbols denote computed conditions, and colors between symbols are interpolated.}
\label{fig:breakup_map}
\end{figure}

\begin{figure}[!tbp]
\centering
\includegraphics[width=\singlefigwidth]{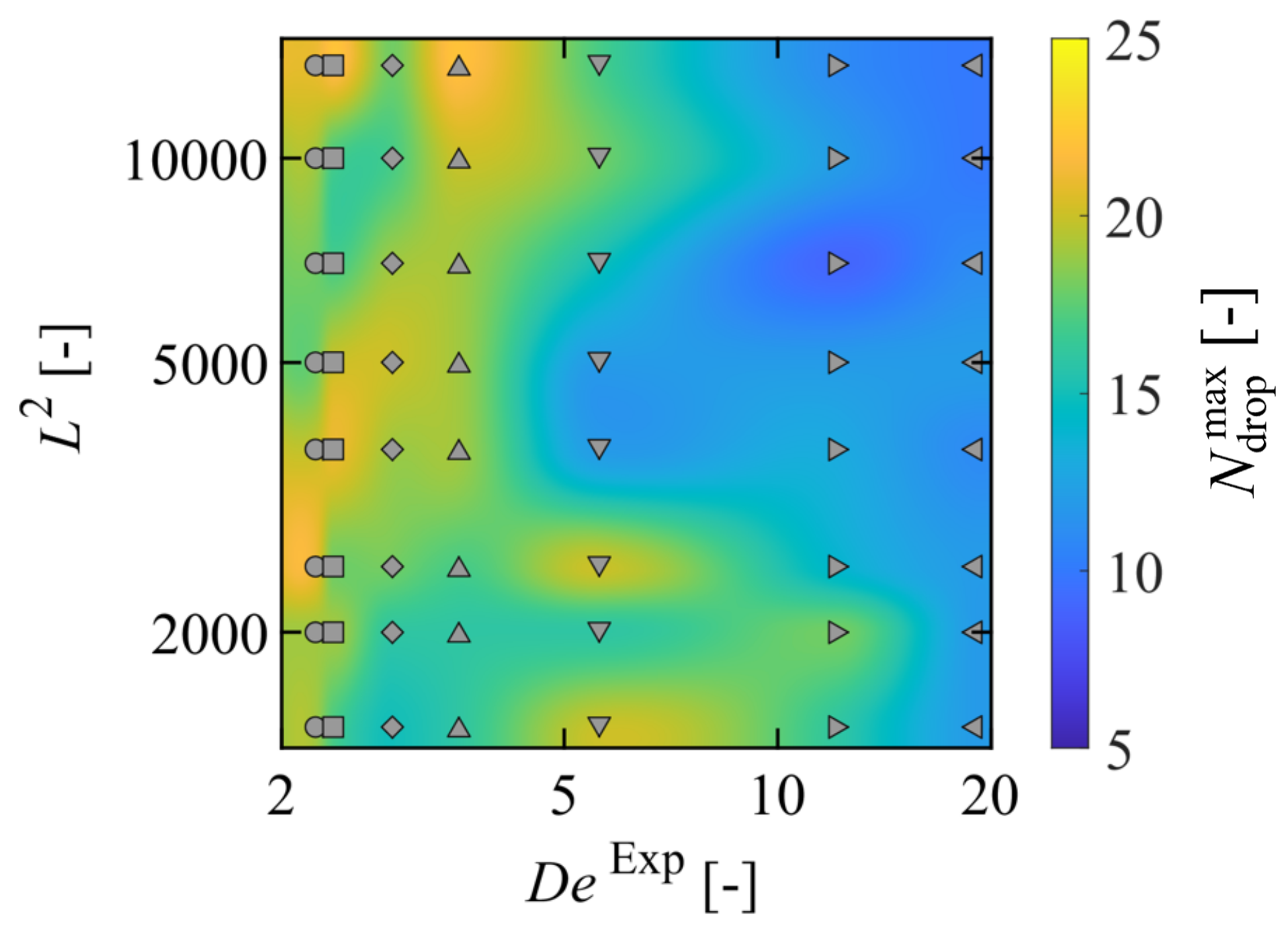}
\caption{Maximum droplet count $N_{\mathrm{drop}}^{\max}$ over $0$--$0.25~\mathrm{ms}$ after the start of ejection, plotted against $De^{\mathrm{Exp}}$ and $L^2$ (horizontal and vertical axes, respectively; both logarithmic). $De^{\mathrm{Exp}}$ is defined by Eq.~(\ref{eq:de_exp}). Each symbol denotes a computed condition; colors between symbols are interpolated.}
\label{fig:droplet_map}
\end{figure}

Figure~\ref{fig:breakup_map} shows a parameter map of the normalized nozzle pinch-off time
$t_{\mathrm{np}}/\lambda_{\mathrm{E}}^{\mathrm{Exp}}$, and Fig.~\ref{fig:droplet_map} shows
the maximum droplet count, $N_{\mathrm{drop}}^{\max}$. In both figures, the horizontal axes represent the experimental
Deborah number $De^{\mathrm{Exp}}$ corresponding to concentration, and the vertical axes represent the finite
extensibility parameter $L^2$; the symbols denote the 56 simulated conditions. The green line in
Fig.~\ref{fig:breakup_map} indicates $t_{\mathrm{np}}/\lambda_{\mathrm{E}}^{\mathrm{Exp}}=1$. Colors represent
the magnitude of each metric, with the values between the symbols interpolated for visualization. For example,
comparing the simulated points vertically at the same $De^{\mathrm{Exp}}$ revealed differences due to $L^2$
at fixed concentration.

The normalized nozzle pinch-off time $t_{\mathrm{np}}/\lambda_{\mathrm{E}}^{\mathrm{Exp}}$ generally decreased
as the experimental Deborah number $De^{\mathrm{Exp}}$ increased (Fig.~\ref{fig:breakup_map}). On the
higher-$De^{\mathrm{Exp}}$ side of the green contour, this ratio is less than unity, and the separation from the
nozzle occurred within a shorter time than the experimentally obtained extensional relaxation time
$\lambda_{\mathrm{E}}^{\mathrm{Exp}}$. The change in $t_{\mathrm{np}}$ with increasing concentration is small
compared to the increase in $\lambda_{\mathrm{E}}^{\mathrm{Exp}}$. For example, at the reference value $L^2=3720$, the three representative low-, medium-, and high-concentration conditions have $t_{\mathrm{np}}=0.0660$, $0.0737$, and $0.0792~\mathrm{ms}$, respectively, increasing with concentration. Thus, a decrease in the normalized value does not imply a decrease in the dimensional pinch-off time. Meanwhile, at a given
$De^{\mathrm{Exp}}$, the normalized nozzle pinch-off time
$t_{\mathrm{np}}/\lambda_{\mathrm{E}}^{\mathrm{Exp}}$ varies slightly with $L^2$, unlike the pronounced $L^2$
dependence observed for the extensional relaxation time (Fig.~\ref{fig:field_tau}).

The maximum droplet count $N_{\mathrm{drop}}^{\max}$ is generally lower for higher experimental Deborah numbers
$De^{\mathrm{Exp}}$ (Fig.~\ref{fig:droplet_map}). Comparisons at fixed concentrations showed that, at
$De^{\mathrm{Exp}}\simeq12.2$ and $18.8$ (corresponding to $c=2.5\times10^{-3}$ and
$5.0\times10^{-3}~\mathrm{wt.\%}$), $N_{\mathrm{drop}}^{\max}$ generally decreases as $L^2$ increases. In
contrast, for the five concentrations in $De^{\mathrm{Exp}}\lesssim5.6$, whether the maximum droplet count
$N_{\mathrm{drop}}^{\max}$ increases or decreases with $L^2$ depends on the concentration. The overall
decrease in the maximum droplet count with increasing concentration corresponds to longer filament lifetimes
shown in Sec.~\ref{sec:concentration_dependence}. For a long input relaxation time, the elastic stress may have
contributed to this trend by persisting and resisting the capillary-driven thinning and breakup. The
maximum droplet count also included temporarily formed satellite droplets. Satellite droplets and the BOAS
structures have been reported to form during local thinning in dilute polymer solutions,\cite{clasen2006beads}
and the differences in droplet count may also reflect how the filament thins and breaks after
nozzle pinch-off.

These results show that detachment from the nozzle and filament breakup responded differently to finite
extensibility. At the two highest concentrations, the normalized nozzle pinch-off time varied relatively little with $L^2$, whereas the maximum droplet count during breakup generally decreased as $L^2$ increased.

\subsection{Polymer-chain stretch in the filament}
\label{sec:stretch_nonuniformity}
\vspace*{-8pt}

\begin{figure*}[!t]
\centering

\includegraphics[width=17cm]{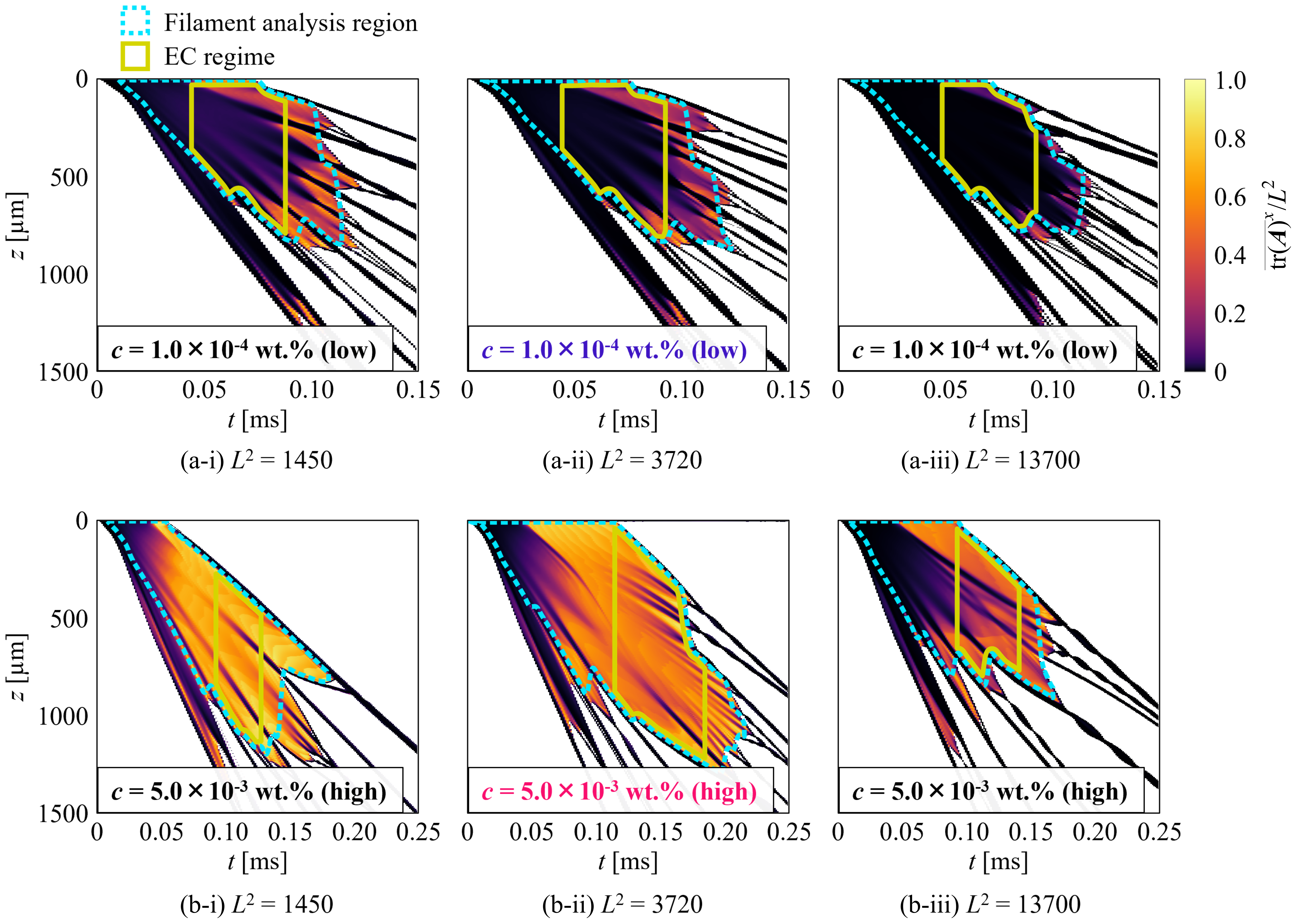}
\caption{Spatiotemporal maps of the radially averaged normalized polymer-chain stretch $\overline{\operatorname{tr}(\bm{A})}^{\,x}/L^2$. The top row (a) shows the representative low-concentration condition ($c=1.0\times10^{-4}~\mathrm{wt.\%}$), and the bottom row (b) shows the representative high-concentration condition ($c=5.0\times10^{-3}~\mathrm{wt.\%}$). Columns (i)--(iii), from left to right, show $L^2=1450$, 3720, and 13700, respectively. Colors show the radial mean of $\operatorname{tr}(\bm{A})/L^2$ within the liquid at each axial position $z$ and time $t$, rather than local cell values. White indicates positions without valid liquid data. Cyan dashed outlines mark the filament-analysis region, and yellow solid outlines bound its EC interval.}
\label{fig:stretch_map}
\end{figure*}

The preceding sections compared the filament shapes and thinning and breakup behavior. Here, we examine the
stretching of the polymer chains within the filament to identify the differences associated with the finite
extensibility. Chain stretch relative to the extension limit was evaluated using the normalized chain stretch
$\operatorname{tr}(\bm{A})/L^2$ as defined in Sec.~\ref{sec:analysis_metrics}. Here,
$\operatorname{tr}(\bm{A})=A_{xx}+A_{\theta\theta}+A_{zz}$, where $A_{xx}$, $A_{\theta\theta}$, and $A_{zz}$
are the radial, azimuthal, and axial diagonal components, respectively. The normalized chain stretch is close
to zero at equilibrium and approaches unity as the chains approach their extension limits.
Figure~\ref{fig:stretch_map} presents the spatiotemporal distribution of the radially averaged normalized chain
stretch $\overline{\operatorname{tr}(\bm{A})}^{\,x}/L^2$ under the representative low-concentration condition
($c=1.0\times10^{-4}~\mathrm{wt.\%}$) in the top row (a) and the representative high-concentration condition
($c=5.0\times10^{-3}~\mathrm{wt.\%}$) in the bottom row (b). In each row, columns (i)--(iii) from left to
right correspond to $L^2=1450$, 3720, and 13700. The cyan dashed outlines mark the filament analysis region and
the yellow solid outlines mark the EC interval in this region.

Under the representative low-concentration condition shown in Figs.~\ref{fig:stretch_map}(a-i)--(a-iii), regions
with a radially averaged normalized chain stretch of approximately 0--0.2 occupied a large portion of the filament,
and regions of high normalized chain stretch that appear later remain spatially limited. In contrast,
under the representative high-concentration condition, regions with values of approximately 0.6--0.9 develop
after ejection and persist until the EC interval (Figs.~\ref{fig:stretch_map}(b-i)--(b-iii)). Even at a fixed
concentration, the axial extent and duration of the regions of high normalized chain stretch depend on $L^2$. At
high concentration, these regions were extensive at $L^2=1450$ and 3720 but narrower at $L^2=13700$. The
oblique bands that extend downstream with time correspond to the flight trajectories of the detached droplet
trains seen in Fig.~\ref{fig:dmin}. Toward the end of the EC interval and thereafter, regions of relatively
high normalized chain stretch appear between the low-stretch bands corresponding to the droplet trajectories.
Comparison of the shapes shown in Fig.~\ref{fig:dmin} identifies these regions as thin filaments connecting
droplets in the BOAS structure, revealing substantial chain stretching within the connecting filaments. At this stage, filament breakup into droplets is considered to proceed as local necks develop under capillary forces. The persistence
of the high normalized chain stretch in the filaments remaining between the droplets, even as the breakup proceeds at
different locations, suggests that elastic responses persisted locally.

\begin{figure}[!t]
\centering
\includegraphics[width=\singlefigwidth]{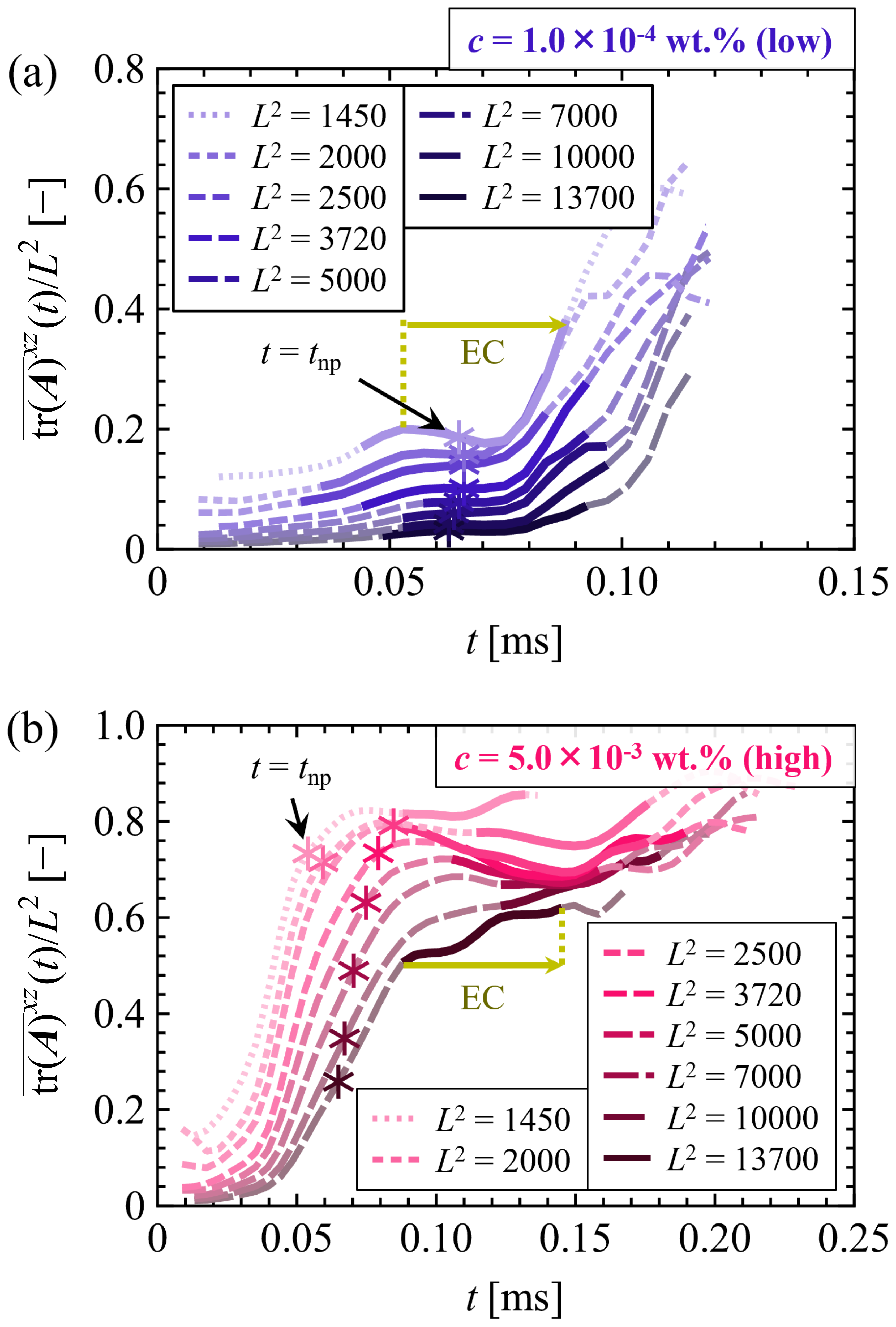}
\caption{Radially and axially averaged normalized polymer-chain stretch $\overline{\operatorname{tr}(\bm{A})}^{\,xz}(t)/L^2$ in the selected thin-filament region versus time $t$ [ms]: (a) low-concentration condition, $c=1.0\times10^{-4}~\mathrm{wt.\%}$; (b) high-concentration condition, $c=5.0\times10^{-3}~\mathrm{wt.\%}$. Darker solid segments denote each condition's EC interval; lighter segments before and after each EC interval use the line styles shown in the legends to identify $L^2$. Yellow arrows schematically indicate the EC intervals. Asterisks mark the nozzle pinch-off time $t_{\mathrm{np}}$ for each curve.}
\label{fig:stretch_time}
\end{figure}

To compare the evolution of differences between the conditions observed in the radially averaged
distributions, we averaged the normalized chain stretch in the axial direction $z$ over the
thin-filament region satisfying $D(z,t)\leq1.4D(t)$ within the filament analysis region
(Sec.~\ref{sec:analysis_metrics}). Figure~\ref{fig:stretch_time} shows the resulting mean normalized chain
stretch $\overline{\operatorname{tr}(\bm{A})}^{\,xz}(t)/L^2$. Panels (a) and (b) show the representative low-concentration condition ($c=1.0\times10^{-4}~\mathrm{wt.\%}$) and high-concentration condition ($c=5.0\times10^{-3}~\mathrm{wt.\%}$), respectively. Darker solid segments indicate EC intervals for each
condition. Before and after this interval, lighter shades are used, and the line styles shown in the legends distinguish $L^2$
conditions. Yellow arrows in both panels schematically indicate the EC intervals, and asterisks on each
curve indicate the nozzle pinch-off time $t_{\mathrm{np}}$.

\begin{figure}[!b]
\centering
\includegraphics[width=\singlefigwidth]{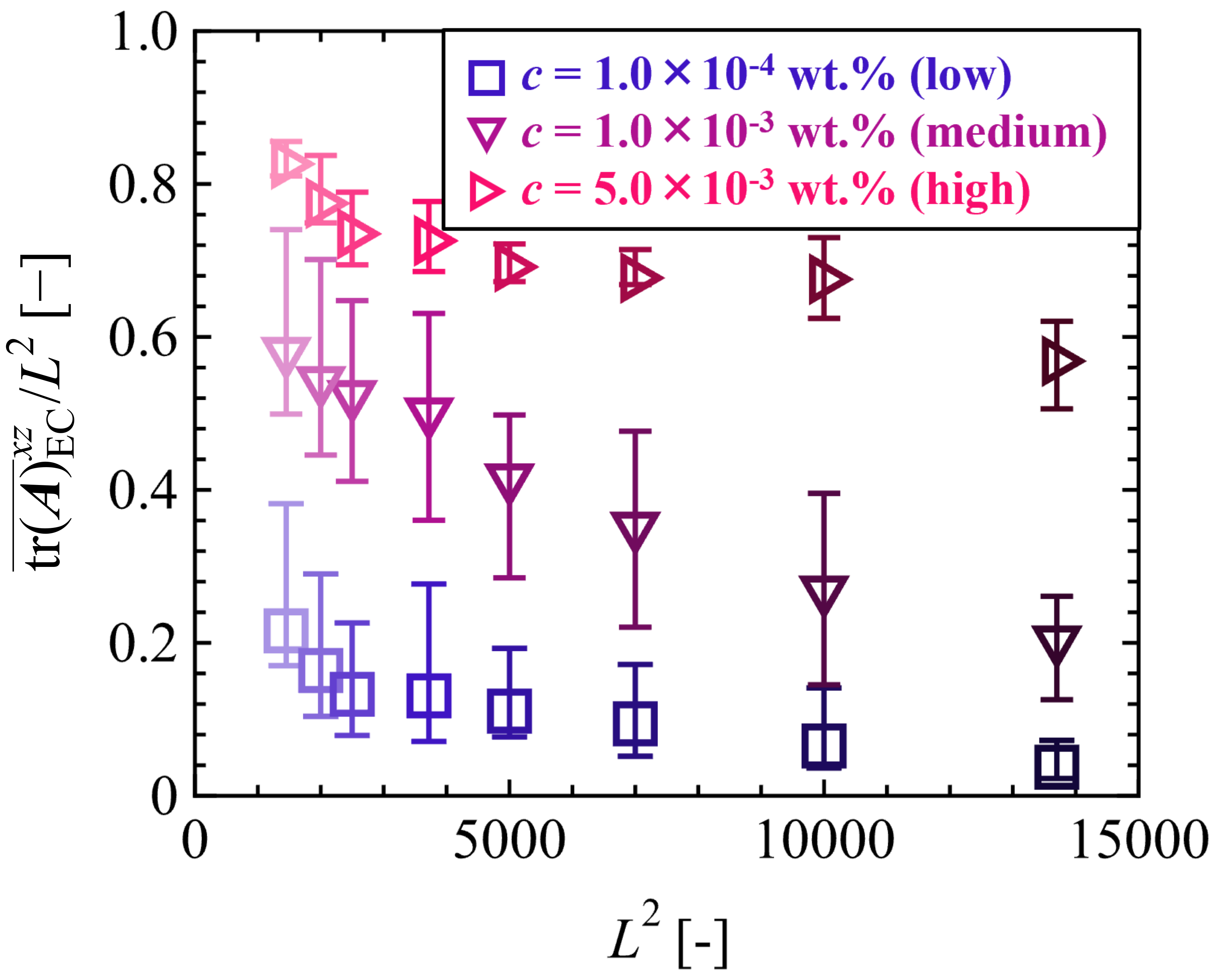}
\caption{EC-interval average of the radially and axially averaged normalized polymer-chain stretch, $\overline{\operatorname{tr}(\bm{A})}^{\,xz}_{\mathrm{EC}}/L^2$, versus $L^2$ for the representative low-, medium-, and high-concentration conditions ($c=1.0\times10^{-4}$, $1.0\times10^{-3}$, and $5.0\times10^{-3}~\mathrm{wt.\%}$, respectively). Vertical bars indicate the temporal minimum--maximum range within each EC interval.}
\label{fig:stretch_ec}
\end{figure}

Under the representative low-concentration condition, the mean normalized chain stretch remained low throughout the
period surrounding nozzle pinch-off at $t_{\mathrm{np}}$ and was lower for a larger $L^2$
(Fig.~\ref{fig:stretch_time}(a)). The nozzle pinch-off times marked by asterisks lie within the EC intervals
shown by the solid segments, and some curves show an increase in the mean normalized chain stretch after detachment.
In Fig.~\ref{fig:stretch_map}(a), the regions of high normalized chain stretch remain confined to part of the
filaments, even when the mean increases. Examining spatiotemporal distributions alongside the mean
values thus relates the increase in the mean normalized chain stretch to the regions where the chains are strongly
stretched. This increase followed the immediate post-ejection stage, suggesting that local thinning
of the detached filaments contributes to chain stretching. Specifically, the axial extensional flow generated as
capillary forces thin the necks may increase the chain stretch. The onset time of the increase and the value
reached depend on $L^2$. The mean normalized chain stretch at each time point reflects not only chain stretching and
relaxation but also changes in the location and extent of the selected thin-filament region.

In contrast, under the representative high-concentration condition, the mean normalized chain stretch
increases rapidly after the start of the ejection ($t=0$) and the differences between the $L^2$ conditions are already evident
near $t_{\mathrm{np}}$ (Fig.~\ref{fig:stretch_time}(b)). This early increase is thought to
correspond to rapid filament stretching associated with inertia as the liquid is accelerated during the brief
ejection. Under this high-concentration condition, the mean normalized chain stretch reached high values
earlier for smaller $L^2$, and many curves maintain values of approximately $0.6$--$0.8$ during the EC
interval. For many curves, the EC interval begins after detachment from the nozzle and the chains are already
substantially stretched. Although gradual decreases or renewed increases occurred during the EC interval in some
cases, the chains remain closer to their extension limit than those under representative low-concentration
conditions. At high concentrations, the input model relaxation time was longer and relaxation was slower relative
to flow-induced stretching, favoring persistence of the initially stretched state
(Eq.~(\ref{eq:fene_p_conformation})). Thus, even for the time intervals identified as EC intervals from the mean
diameter, the preceding stretching process and the order of EC onset and nozzle pinch-off differ with
concentration. These differences are consistent with the longer persistence of thin filaments and the slower
diameter decay under the high-concentration condition (the high-concentration column in Fig.~\ref{fig:dmin}
and Fig.~\ref{fig:compare_exp}(b)).

We compared chain stretch during the EC interval across concentrations and values of the finite extensibility
parameter. For this comparison, we included the representative medium-concentration condition alongside the representative low- and
high-concentration conditions shown in Fig.~\ref{fig:stretch_time} and time-averaged the mean normalized chain stretch
over the EC interval for each condition. Figure~\ref{fig:stretch_ec} shows the time-averaged
$\overline{\operatorname{tr}(\bm{A})}^{\,xz}_{\mathrm{EC}}/L^2$ as a function of $L^2$ for a representative
low-concentration condition ($c=1.0\times10^{-4}~\mathrm{wt.\%}$), medium-concentration condition
($c=1.0\times10^{-3}~\mathrm{wt.\%}$), and high-concentration condition ($c=5.0\times10^{-3}~\mathrm{wt.\%}$).
Hereafter, we refer to this quantity as the EC-interval average of the mean normalized chain stretch. Vertical bars
span the minimum and maximum values of the mean normalized chain stretch within the EC interval of each condition.

\begin{figure*}[!t]
\centering

\includegraphics[width=17cm]{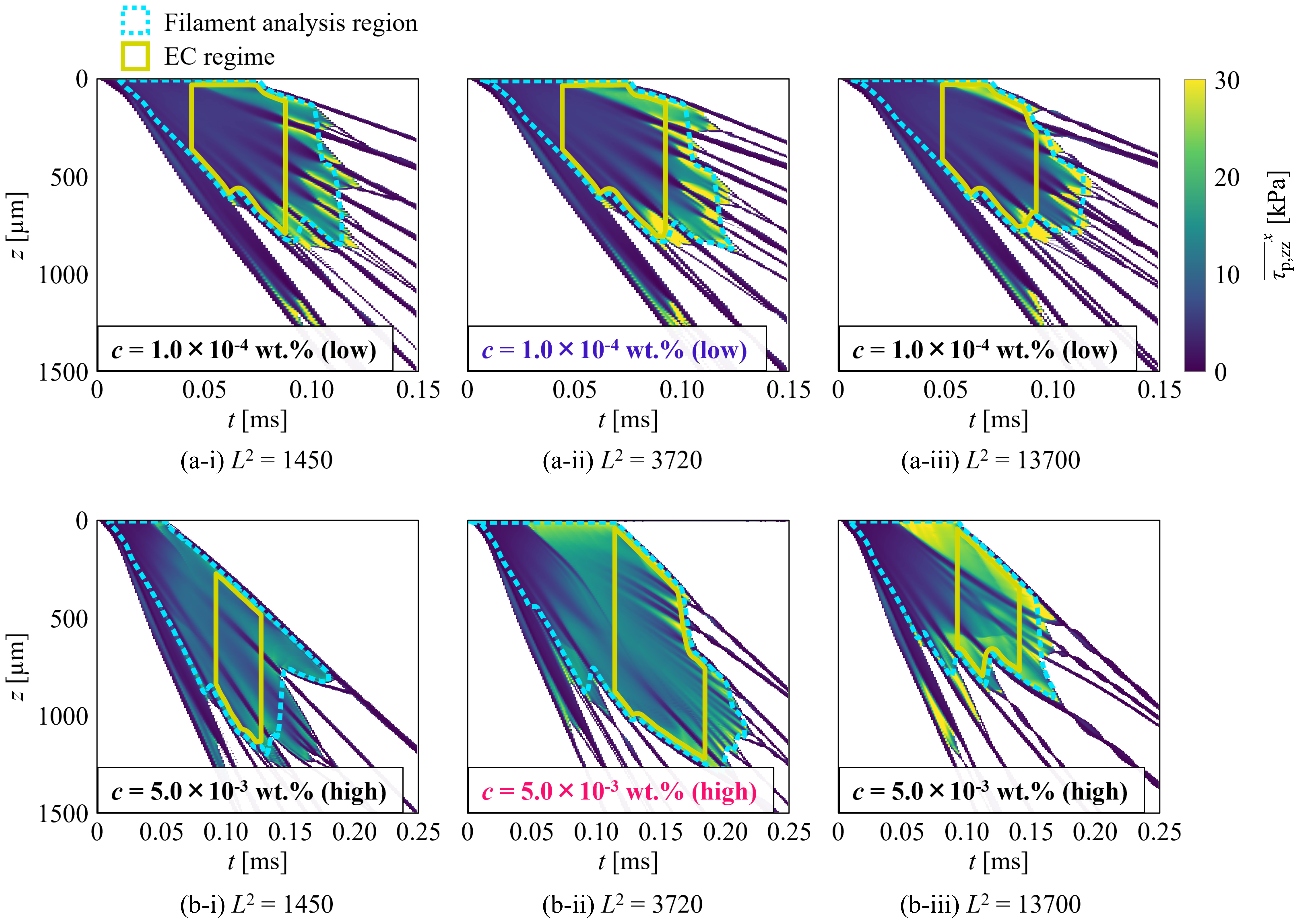}
\caption{Spatiotemporal maps of the radially averaged axial polymer stress $\overline{\tau_{\mathrm{p},zz}}^{\,x}$. The top row (a) shows a representative low-concentration condition ($c=1.0\times10^{-4}~\mathrm{wt.\%}$), and the bottom row (b) shows the representative high-concentration condition ($c=5.0\times10^{-3}~\mathrm{wt.\%}$). Columns (i)--(iii), from left to right, show $L^2=1450$, 3720, and 13700, respectively. Colors show the radial mean of $\tau_{\mathrm{p},zz}$ within the liquid at each axial position $z$ and time $t$ rather than the local cell values. Values above 30 kPa are shown in the color corresponding to 30 kPa. White indicates the positions without valid liquid stress data. The cyan dashed outlines mark the filament analysis region and the yellow solid outlines mark the EC interval.}
\label{fig:stress_map}
\end{figure*}

At a given $L^2$, the EC-interval average of the mean normalized chain stretch was the highest under the representative high-concentration condition, followed by the medium- and low-concentration conditions. At all three
representative concentrations, this average generally decreases with increasing $L^2$. In particular, the
difference between the low-$L^2$ and high-$L^2$ ranges is greater at the representative medium concentration
than that at the representative low concentration. Because this quantity represents the chain stretch relative to the
extension limit, its decrease does not imply a decrease in absolute chain stretch. Stretching relative to the
extension limit depends not only on the finite extensibility parameter $L^2$ but also on the balance between
flow-induced stretching and relaxation. This comparison indicates that the stretch relative to the extension limit
varies with concentration and finite extensibility. In the next section, we examine the spatiotemporal
distribution of the polymer stress shown in Fig.~\ref{fig:stress_map} and its temporal evolution to investigate
the relationship between the internal polymer responses and filament thinning.

\subsection{Spatiotemporal distribution and evolution of polymer stress}
\label{sec:stress_nonuniformity}
We examined how chain stretch relates to thinning, as described in the preceding section, from the
perspective of polymer stress. Figure~\ref{fig:stress_map} shows spatiotemporal distributions of radially
averaged axial polymer stress $\overline{\tau_{\mathrm{p},zz}}^{\,x}$ for the same $c$ and $L^2$ as in
Fig.~\ref{fig:stretch_map}. The top row, (a-i)--(a-iii), represents the low-concentration condition
($c=1.0\times10^{-4}~\mathrm{wt.\%}$), and the bottom row, (b-i)--(b-iii), the high-concentration condition
($c=5.0\times10^{-3}~\mathrm{wt.\%}$). The columns show $L^2=1450$, 3720, and 13700 from left to right. Cyan and
yellow outlines mark the same filament analysis region and EC interval, as shown in Fig.~\ref{fig:stretch_map},
respectively.

Under the representative low-concentration condition, the regions in which the radially averaged axial polymer stress
$\overline{\tau_{\mathrm{p},zz}}^{\,x}$ reached high values of approximately $20$--$30~\mathrm{kPa}$ were
confined to a part of the filament analysis region (Figs.~\ref{fig:stress_map}(a-i)--(a-iii)). Under the representative high-concentration condition, these high-stress regions extended over a wider axial range than
those at low concentrations. They also persisted for long periods
(Figs.~\ref{fig:stress_map}(b-i)--(b-iii)). In particular, extensive high-stress regions were observed over a
longer time interval at $L^2=3720$ than at $L^2=1450$ or 13700. Thus, the effects of the polymer concentration and
finite extensibility are evident not only in the magnitude of the axial polymer stress but also in the spatial
extent and duration of high-stress regions.

Together, these maps and the normalized chain-stretch distributions (Fig.~\ref{fig:stretch_map}) show that
under the representative low-concentration condition, regions of substantial chain stretching and high stress
occupy only a narrow portion of the filament analysis region. Differences owing to $L^2$ in these narrow regions
may be reduced by spatial averaging, which includes the surrounding regions with lower stretch and stress. This
spatial nonuniformity suggests that the local balance between the elastic and capillary forces may vary with
position even during the overall EC response, as identified from the mean diameter. Analyzing the spatiotemporal
distributions alongside the mean values reveals localized internal responses that are less apparent when
thinning is evaluated using the mean diameter alone. Future comparisons using different locations and widths of
the evaluation region could clarify in greater detail how local responses contribute to spatial averages.

\begin{figure}[!t]
\centering
\includegraphics[width=\singlefigwidth]{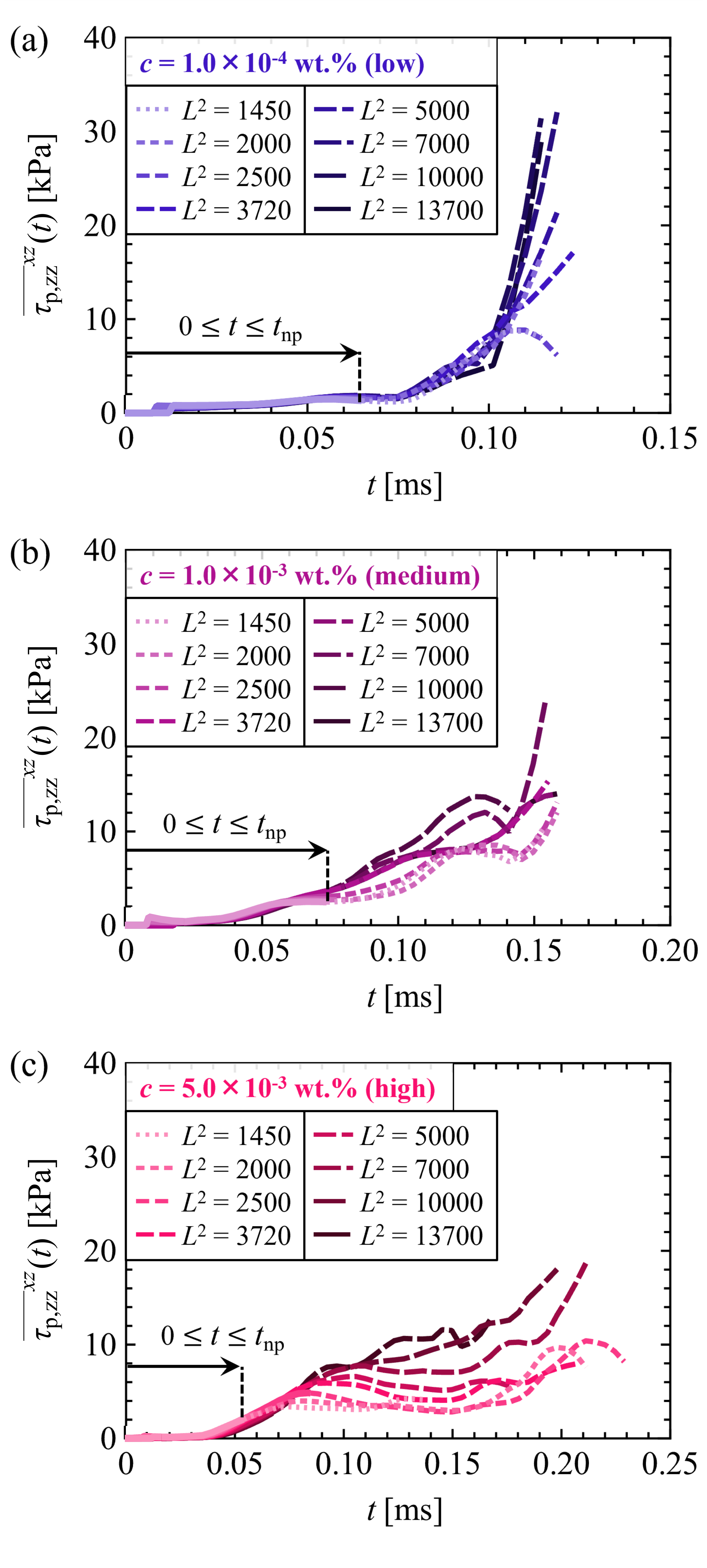}
\caption{Radially and axially averaged axial polymer stress $\overline{\tau_{\mathrm{p},zz}}^{\,xz}(t)$ (kPa) in the thin-filament region: (a) $c=1.0\times10^{-4}$, (b) $1.0\times10^{-3}$, and (c) $5.0\times10^{-3}~\mathrm{wt.\%}$. Darker colors indicate increasing $L^2$, as shown in the legends. The solid segments extend to each curve's nozzle pinch-off time $t_{\mathrm{np}}$; the subsequent segments use the line styles shown in the legends. Arrows schematically indicate pre-pinch-off intervals, rather than a common $t_{\mathrm{np}}$ for all curves.}
\label{fig:stress_history}
\vspace{\baselineskip}
\end{figure}

Next, Figs.~\ref{fig:stress_history}(a)--(c) show the mean stress
$\overline{\tau_{\mathrm{p},zz}}^{\,xz}(t)~[\mathrm{kPa}]$ for the low, medium, and
high-concentration conditions ($c=1.0\times10^{-4}$, $1.0\times10^{-3}$, and
$5.0\times10^{-3}~\mathrm{wt.\%}$), respectively. The spatial average over the thin-filament region is used to
compare the effects of finite extensibility on the stress at each time. Each curve is shown as a solid line up
to the nozzle pinch-off time $t_{\mathrm{np}}$ and uses the line style indicated in the legend thereafter. In
each panel, darker colors indicate larger $L^2$, and the arrows schematically indicate the time ranges from
the start of ejection to nozzle pinch-off.

The mean stress $\overline{\tau_{\mathrm{p},zz}}^{\,xz}(t)$ increased gradually from the early stage of
ejection at all concentrations. When the stresses at a fixed concentration were compared over a common time
interval before nozzle pinch-off, the differences between the $L^2$ conditions were relatively small. After detachment, these differences increased, including those under the representative low-concentration condition, and the mean stress was generally higher for larger $L^2$. Under the representative high-concentration condition,
the mean stress temporarily decreased after detachment in the lower-$L^2$ cases, whereas it continued to
increase for higher-$L^2$ cases (Fig.~\ref{fig:stress_history}(c)). Under the representative low-concentration condition, the differences among the conditions became more evident as the stress
increased after detachment (Fig.~\ref{fig:stress_history}(a)). Thus, the effects of finite extensibility are
also evident in the contrasting stress evolution during post-detachment thinning.

\begin{figure}[!t]
\centering
\includegraphics[width=\singlefigwidth]{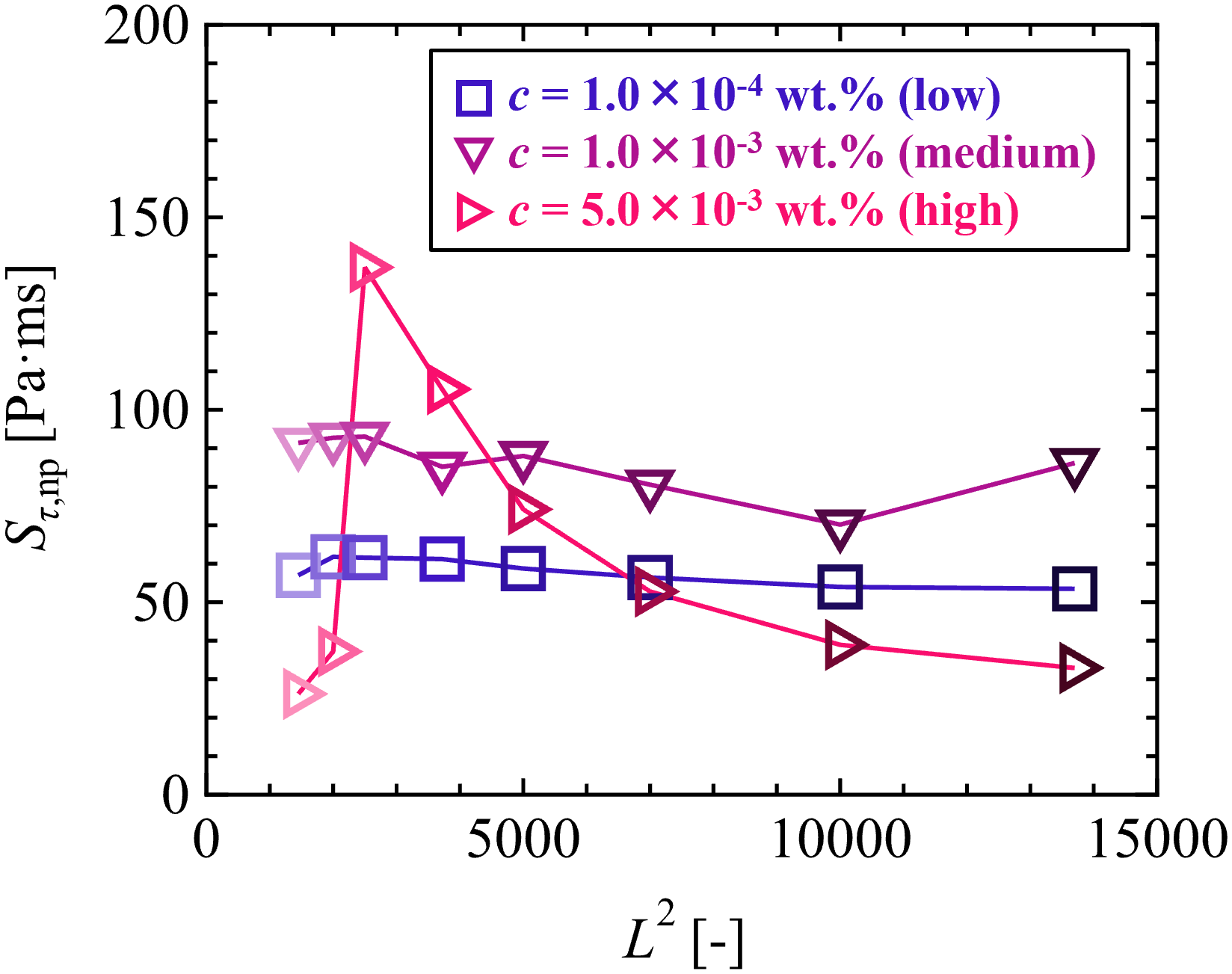}
\caption{Pre-pinch-off stress integral $S_{\tau,\mathrm{np}}$ versus $L^2$ at representative low, medium, and high concentrations ($c=1.0\times10^{-4}$, $1.0\times10^{-3}$, and $5.0\times10^{-3}~\mathrm{wt.\%}$, respectively). Symbol shapes and color families distinguish the concentrations; darker symbols indicate larger $L^2$. Lines connecting the data points at each concentration are guides to the eye. The stress averaged radially and axially over the selected thin-filament region is integrated from $t=0$ to each condition's nozzle pinch-off time $t_{\mathrm{np}}$.}
\label{fig:stress_integral}
\end{figure}

To compare both the magnitude and duration of the mean axial polymer stress, we integrate it over time up to nozzle pinch-off.
The resulting pre-pinch-off stress integral $S_{\tau,\mathrm{np}}~[\mathrm{Pa{\cdot}ms}]$ is defined as
\begin{equation}
S_{\tau,\mathrm{np}}=\int_0^{t_{\mathrm{np}}}\overline{\tau_{\mathrm{p},zz}}^{\,xz}(t)\,\mathrm{d}t.
\label{eq:stress_history_integral}
\end{equation}
For each stress curve in Fig.~\ref{fig:stress_history}, this quantity corresponds to the area between the
curve and the time axis from $t=0$ to $t=t_{\mathrm{np}}$ and reflects both the magnitude and duration of the
stress generated up to the nozzle pinch-off. The integration interval was not limited to the period before the
onset of the EC regime but extended to the nozzle pinch-off time for each condition.
Figure~\ref{fig:stress_integral} shows $S_{\tau,\mathrm{np}}$ as a function of $L^2$ for representative
low-, medium-, and high-concentration conditions ($c=1.0\times10^{-4}$, $1.0\times10^{-3}$, and
$5.0\times10^{-3}~\mathrm{wt.\%}$). Symbol shapes and color families distinguish the concentrations; within
each concentration series, the darker symbols indicate a larger $L^2$.

Variation in the pre-pinch-off stress integral $S_{\tau,\mathrm{np}}$ with the finite extensibility
parameter $L^2$ is relatively small under the representative low- and medium-concentration conditions. In
contrast, under the representative high-concentration condition, it increases with $L^2$ and reaches a
peak at $L^2=2500$ before decreasing. This trend, with small variations at low and medium concentrations and
a large nonmonotonic variation at high concentration, is also observed for the extensional relaxation time
$\lambda_{\mathrm{E}}^{\mathrm{Sim}}$ shown in Fig.~\ref{fig:field_tau}. 

We consider this nonmonotonicity in terms of the stress evolution shown in Fig.~\ref{fig:stress_history}(c). Before
pinch-off, the mean stresses were relatively similar across the $L^2$ conditions when compared at the same
time. However, the nozzle pinch-off time differs among the conditions, which changes how much of the rising-stress
period contributes to the integration. These differences in pinch-off time are considered to be strongly
reflected in the pre-pinch-off stress integral for the representative high-concentration condition in
Fig.~\ref{fig:stress_integral}. At this concentration, the EC-interval average of the mean normalized chain stretch
generally decreases with increasing $L^2$, whereas the pre-pinch-off stress integral exhibits a nonmonotonic
response also observed in the extensional relaxation time. This correspondence suggests a link between the
effects of finite extensibility on stress history up to nozzle pinch-off and its effects on thinning
behavior in the EC regime.

\section{Conclusions}

In this study, we used the FENE-P model to simulate filament stretching, thinning, and breakup in
very dilute aqueous PEO solutions under conditions representative of ejection from a piezo-driven extensional
rheometer equipped with a DOD head. The simulations captured the experimentally observed trends for longer
filament persistence and fewer satellite droplets with increasing concentrations. Furthermore, we used the
extensional relaxation time obtained from DOD measurements at each concentration as the model input. Our
simulations at the reference value $L^2=3720$ reproduced the transition from a nearly
concentration-independent response at low concentrations to a power-law increase with concentration in the
extensional relaxation times, as evaluated from the simulated diameter decay. The concentration-scaling exponents
$m$ agreed well, with values of approximately 0.66 for the DOD measurements and approximately 0.65 for the
simulations.

For each of the seven polymer concentrations ($c=5.0\times10^{-5}$--$5.0\times10^{-3}~\mathrm{wt.\%}$), we
fixed the input model relaxation time and compared eight values of the finite extensibility parameter
$L^2$ ($1450$--$13700$). The comparison of the 56 conditions revealed that the effects of finite extensibility
depended on the concentration. The extensional relaxation time $\lambda_{\mathrm{E}}^{\mathrm{Sim}}$ varied only slightly
under representative low- and medium-concentration conditions, whereas under the representative high-concentration condition ($c=5.0\times10^{-3}~\mathrm{wt.\%}$), it first increased and then decreased
as $L^2$ increased, reaching a peak at $L^2=3720$. In addition, at the two highest concentrations,
increasing $L^2$ was accompanied by a general decrease in the maximum droplet count $N_{\mathrm{drop}}^{\max}$. These
results show that finite extensibility influences the filament thinning rates and droplet formation during
breakup.

The spatiotemporal distributions and spatial averages of chain stretch and polymer stress within the
filament revealed that regions of high stretch and stress were localized under the representative low-concentration condition, whereas they extended over a wide range and persisted for a long time under
the representative high-concentration condition. Under the representative low-concentration condition, some curves
show an increase in the mean normalized chain stretch after the nozzle pinch-off. In contrast, under the representative high-concentration condition, chain stretching developed from the early stage of ejection, and
the EC interval began after detachment for many curves. In particular, the nonuniform stress distribution at
a representative low concentration suggests that the local balance between the elastic and capillary forces may
vary with position, even during the overall EC response identified from the mean diameter.

At all three representative concentrations, the EC-interval average of the mean normalized chain stretch generally
decreased with increasing $L^2$. In contrast, the pre-pinch-off stress integral $S_{\tau,\mathrm{np}}$ and
extensional relaxation time $\lambda_{\mathrm{E}}^{\mathrm{Sim}}$ varied slightly under representative low-
and medium-concentration conditions, whereas both varied nonmonotonically, with each exhibiting a peak as a function of $L^2$
under the representative high-concentration condition. Evaluating both the magnitude of the stress and its duration up to nozzle pinch-off captured a response to finite extensibility also observed in the extensional relaxation time. Our simulations related the effects of concentration and finite
extensibility on filament thinning to the internal distributions of chain stretch and stress and to stress accumulation up to
nozzle pinch-off.

\begin{acknowledgments}
This work was supported by the Project for Discovering and Supporting Young Researchers by Public and Private
Sectors (JPNP20004), subsidized by the New Energy and Industrial Technology Development Organization (NEDO).
\end{acknowledgments}

\section*{Author Contributions}
Haruki Ishikawa: Data curation (lead); Formal analysis (lead); Investigation (lead); Visualization (lead); Writing -- original draft (lead).
Masakazu Muto: Formal analysis (supporting); Methodology (lead); Supervision (supporting); Writing -- review \& editing (equal).
Tomohiro Nimura: Formal analysis (supporting); Writing -- review \& editing (equal).
Shinji Tamano: Conceptualization (lead); Formal analysis (equal); Supervision (lead); Writing -- review \& editing (equal).

\section*{Conflict of Interest}
The authors have no conflicts of interest to disclose.

\section*{Data Availability Statement}
Data supporting the findings of this study are available from the corresponding author upon reasonable
request.

\section*{References}
\bibliography{references}

\end{document}